\documentclass[10pt, english,pra,aps,twocolumn,floatfix,superscriptaddress, nofootinbib]{revtex4-2}
\usepackage{comment}
\usepackage{braket}
\usepackage{physics}
\usepackage{amsmath, amssymb}
\usepackage{float}
\usepackage{comment}
\usepackage{tikz}
\usetikzlibrary{quantikz2}
\usetikzlibrary{positioning,shadows,shapes,arrows}
\usepackage{dsfont}
\usepackage{geometry}
\usepackage{xcolor}
\usepackage{graphicx}
\usepackage{dcolumn}
\usepackage{bm}
\usepackage{hyperref}
\usepackage{microtype}
\usepackage{amsthm}
\usepackage{xcolor}
\newtheorem*{mainresult}{Proposition}

\usepackage{bm,times}
\usetikzlibrary{positioning,fit,arrows.meta}

\usetikzlibrary{arrows.meta}

\usepackage[dvipsnames]{xcolor}

\begin{document}

\title{Compressibility of randomized quantum measurement records reveals entanglement and criticality}

\author{Zahra Farahmand}
\email{zfarahmand@ethz.ch}
\affiliation{
\textit{Department of Physics, ETH Z\"urich, Z\"urich 8093, Switzerland} \\
    \textit{Institute for Theoretical Physics, ETH Z\"urich, Z\"urich 8093, Switzerland} \\[1em]}
\author{Nicola Togni}
\affiliation{
\textit{Department of Physics, ETH Z\"urich, Z\"urich 8093, Switzerland} \\
    \textit{Institute for Theoretical Physics, ETH Z\"urich, Z\"urich 8093, Switzerland} \\[1em]}
\author{Anna Dawid}
\affiliation{
    \textit{$\langle aQa^L\rangle$ Applied Quantum Algorithms -- Leiden Institute of Advanced Computer Science} \\
    \textit{\& Leiden Institute of Physics, Universiteit Leiden, The Netherlands} \\[1em]}
\author{Juan Carrasquilla}
\email{jcarrasquill@ethz.ch}
\affiliation{
\textit{Department of Physics, ETH Z\"urich, Z\"urich 8093, Switzerland} \\
    \textit{Institute for Theoretical Physics, ETH Z\"urich, Z\"urich 8093, Switzerland} \\[1em]}

\begin{abstract}
    Quantum correlations underlie emergent collective phenomena in many-body systems, including quantum phase transitions. Entanglement measures are powerful tools for characterizing these phenomena, but remain challenging to evaluate in large systems. Randomized measurement protocols offer an experimentally accessible route to probing quantum correlations and entanglement measures. Here, we take a complementary perspective and investigate what classical information-theoretic properties of randomized measurement records reveal about the underlying quantum state. We focus on the Shannon entropy of randomized Pauli measurement outcomes, termed the randomized measurement entropy (RME), which is directly linked to the compressibility of the data. We show that the RME of ground states signals phase transitions in transverse-field Ising and Heisenberg XXZ Hamiltonians. We derive lower bounds relating the RME to the entanglement within a quantum state and show that, for pure states, the RME can also certify entanglement. To study the RME directly from measurement records, we propose two data-driven approaches: a proxy based on lossless data compression and an estimator based on generative neural networks, which we connect through arithmetic coding. Finally, we study the classical Fisher information of the randomized measurement records as a complementary diagnostic of phase transitions. Together, these results connect the compressibility of classical measurement records to quantum entanglement, opening new avenues for probing quantum many-body phenomena directly from randomized measurement data. 
    
\end{abstract}


\maketitle
\section{Introduction}

Quantifying entanglement in many-body systems is central to characterizing quantum correlations, yet remains challenging both theoretically and experimentally~\cite{RevModPhys.81.865, RevModPhys.80.517, Frérot_2023}. For pure bipartite states, entanglement is well understood and quantified by the von Neumann entropy of the reduced density matrix. In contrast, even for pure multipartite states, no single scalar measure captures the full structure and distribution of entanglement among all subsystems~\cite{PhysRevA.62.062314,Frérot_2023, MA20252489}. Several measures therefore capture different facets of entanglement in many-body systems, including entanglement entropies or negativity across selected bipartitions~\cite{Islam2015,PhysRevA.65.032314}, pairwise concurrence after tracing out or measuring the remaining parties~\cite{PhysRevA.66.032110, PhysRevA.71.042306}, and geometric measures of multipartite entanglement~\cite{PhysRevA.68.042307}. These measures have provided important insights into quantum many-body phenomena, including conventional quantum phase transitions~\cite{Osterloh2002, PhysRevA.66.032110, Li_2024, PhysRevB.82.155120,PhysRevE.93.022128}, topological phase transitions~\cite{PhysRevLett.96.110404}, and measurement-induced entanglement transitions~\cite{PhysRevB.98.205136,PhysRevX.9.031009}.

Experimentally accessing entanglement in quantum many-body systems is challenging, as full quantum state tomography requires resources that grow exponentially with system size~\cite{Haffner2005}. Randomized measurement protocols offer an experimentally accessible alternative, enabling the estimation of entanglement-related quantities, such as subsystem Rényi entropies and partial-transpose moments, without explicitly reconstructing the quantum state~\cite{huang2020predicting,Elben2023,doi:10.1126/science.aau4963,PhysRevLett.125.200501,CIESLINSKI20241}. Even though estimating entanglement and other global properties of the quantum state typically requires a number of measurements or classical postprocessing resources growing exponentially in the system size, under suitable assumptions, these can be estimated from local randomized measurements with only polynomial resources~\cite{PhysRevX.14.031035}. 

While randomized measurement protocols are typically designed to infer quantum properties through suitable classical post-processing of measurement outcomes, here we take a complementary perspective and ask what we can learn about a quantum many-body state directly from the information-theoretic properties of its classical measurement records, without explicitly reconstructing quantum observables or entanglement measures. In particular, can the amount of classical information required to store these records reveal patterns of quantum entanglement and collective phenomena in the underlying state?

To study this question, we probe the correlations in many-body systems via the \textit{compressibility} of the measurement records. Lossless data compression exploits statistical structure in the data, with the Shannon entropy of the underlying probability distribution setting the fundamental limit to compression~\cite{Shannon1948,CoverThomasDataCompression05,1055714}. This connection provides a practical route to estimating entropy directly from samples~\cite{CoverThomasDataCompression17} and has been exploited to investigate thermodynamic entropy and phase transitions in classical many-body systems~\cite{PhysRevE.91.023306,PhysRevX.9.011031,PhysRevLett.123.178102}.

In quantum many-body systems, studies of fixed-basis measurement statistics have revealed universal properties, such as the central charge~\cite{PhysRevB.90.075132,Kyllu2026,PhysRevB.80.184421}, while lossless compression of these records has been shown to capture signatures of phase transitions~\cite{chen2025zippingmanybodyquantumstates}. Machine learning has also enabled identification of phase transitions directly from such fixed-basis measurement snapshots~\cite{carrasquilla_machine_2017, bohrdt_analyzing_2021, miles_machine_2023, PhysRevResearch.5.013082, schoulepnikoff_discovering_2026, cybinski_tetriscnn_2026}. Despite these successes, fixed-basis measurement statistics have fundamental limitations in capturing quantum correlations. For instance, although their classical mutual information provides a lower bound on the entanglement entropy of pure states~\cite{PhysRevResearch.7.L022023}, it can vanish even for states exhibiting volume-law entanglement. In contrast, randomized measurements can provide an informationally complete classical representation of the quantum state, capturing information inaccessible to a single measurement basis. This motivates us to investigate the extent to which the compressibility of randomized measurement records reflects the entanglement structure and phase diagram of quantum many-body systems.

\begin{figure}[t]
    \centering
    \includegraphics[width=\linewidth]{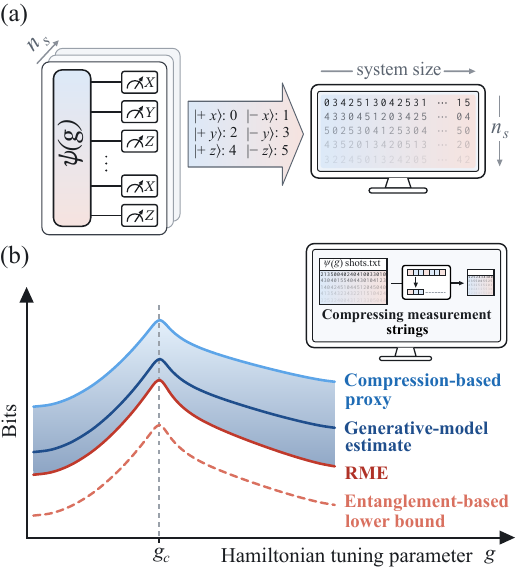}
    \caption{\textbf{Signatures of quantum phase transitions in the compressibility of randomized Pauli measurement records.} (a) In a single measurement shot, all $N$ spins of the ground state $|\psi(g)\rangle$, with $g$ the Hamiltonian tuning parameter (e.g., the transverse field in the TFIM), are measured at once, each in its own randomly chosen Pauli basis. The outcome of the shot is stored as a string of $N$ digits. Repeating this procedure $n_s$ times yields the measurement records, a data set of $n_s$ such strings. Since randomized Pauli measurements are informationally complete, these records form an approximate classical representation of the state.
    (b) Schematic of our results for the TFIM. The randomized measurement entropy (RME), the Shannon entropy of these records, peaks near the critical point, signaling the phase transition. Lossless data compression gives a proxy that reproduces this behavior qualitatively, generative models estimate the RME accurately, and ground-state entanglement bounds it from below.}
    \label{fig:schematic}
\end{figure}

Here, we investigate randomized Pauli measurements, a form of local measurement in which each qubit is independently measured in a randomly chosen Pauli basis~\cite{ paini2019approximatedescriptionquantumstates, huang2020predicting, Carrasquilla2019, Guta_2020, PhysRevLett.129.220502}, as illustrated in Fig.~\ref{fig:schematic}(a). We define randomized measurement entropy (RME) as the Shannon entropy of the resulting measurement outcomes. Studying the ground states of one- and two-dimensional transverse-field Ising models (TFIM) and the one-dimensional Heisenberg XXZ model, we show that RME captures signatures of quantum phases and phase transitions. We establish a connection between RME and entanglement through analytical lower bounds and show that, for pure states, RME exceeding the maximum attainable by fully separable states certifies entanglement.

To access RME directly from measurement records, we introduce two scalable data-driven approaches: lossless data compression, which provides a proxy for RME through the normalized compressed length of measurement strings, and neural generative modeling, which estimates RME by learning the underlying probability distribution~\cite{Torlai2018,Carrasquilla2019,annurev-conmatphys-031119-050651,PRXQuantum.2.020348,Schmale2022,Cha_2022,Lange2023adaptivequantum}. Both approaches capture signatures of quantum phase transitions, with generative models providing accurate entropy estimates from relatively few measurement shots [Fig.~\ref{fig:schematic}(b)]. We connect these approaches through arithmetic coding, which converts learned probability distributions into a lossless compression algorithm. 

As a complementary diagnostic, we investigate the classical Fisher information (CFI) of randomized measurement records, a lower bound on the quantum Fisher information that quantifies their sensitivity to changes in Hamiltonian parameters. We show that CFI captures the quantum phase transition in the one-dimensional TFIM and that a single transformer can estimate both RME and CFI across system sizes and transverse-field strengths. Together, our results establish a connection between the compressibility of classical measurement records and quantum entanglement, offering an approach to probing quantum criticality from experimentally accessible measurement data.

\section{Methods}
Here, we introduce randomized Pauli measurements, RME, and lossless data compression. We then describe the data-driven approaches we use to probe RME, based on lossless compression algorithms and generative models. Finally, we discuss arithmetic coding and present the Hamiltonians we studied in this work. 

\subsection{Randomized Pauli measurement and Randomized Measurement Entropy (RME)}
\label{sec-RM}
Randomized Pauli measurement and its associated Shannon entropy can be defined in two equivalent forms. It can be expressed either as the outcome entropy of an informationally complete positive operator-valued measure (IC-POVM), or as the average measurement entropy over randomly selected Pauli bases (up to a constant value).

On a single qubit,  an IC-POVM describing a uniformly random measurement on either $X$, $Y$, or $Z$ basis consists of six operators given as $\mathbf{M} = \{M_{(a)}=\frac{1}{3}\ketbra{a}{a} \}_a$, where $a \in \{\pm x, \pm y, \pm z\}$ refers to the eigenstates of the corresponding Pauli operators. The factor $\frac{1}{3}$ ensures that a single spin is independently measured in one of the three Pauli bases with equal probability. We can construct an IC-POVM for a system of $N$ spins via a tensor product of single-qubit IC-POVM elements $\mathbf{M} = \{M_{\bm a} = M_{a_1} \otimes M_{a_2} \otimes \dots \otimes M_{a_N}\}_{\bm a}$, having $6^N$ measurement outcomes. According to Born's rule, the probability of observing a specific measurement shot $\bm{a}=(a_1,\dots,a_N)$ of the state $\varrho$ is $p_{\text{RM}}(\bm{a}) = \operatorname{Tr}(\varrho \; M_{a_1} \otimes \dots \otimes M_{a_N})$. We store a measurement shot as a string of digits, each taking a value in $\{0,1,\dots,5 \}$, as shown in Fig.~\ref{fig:schematic}(a). 

Randomized Pauli measurements have been extensively studied within the classical-shadow framework~\cite{huang2020predicting, Elben2023, CIESLINSKI20241}, which efficiently estimates observables via classical post-processing, and in neural-network quantum state tomography. They are also equivalent to applying a random unitary operation $U$ drawn from the local single-qubit Clifford unitary ensemble, followed by measuring the system in the computational basis.

The Shannon entropy of the outcome distribution obtained by measuring each spin of the state $\varrho$ in random Pauli basis is expressed as $S_{\text{RM}}(\varrho) = -\sum_{\bm{a}} p_{\text{RM}}(\bm{a}) \log_2 p_{\text{RM}}(\bm{a})$. In the rest of the paper, we call this entropy the Randomized Measurement Entropy. 

Alternatively, each single-qubit outcome can be written as $a=(b,r)$, where $b\in\{X,Y,Z\}$ is the chosen Pauli basis and $r\in\{-1,+1\}$ is the corresponding measurement result; for example, $a=+y$ corresponds to $(b,r)=(Y,+1)$. Thus, a complete measurement record is $\bm a=(\bm b,\bm r)$, with probability
$p_{\mathrm{RM}}(\bm a)=q(\bm b)\,p(\bm r \mid \bm b)$, where $q(\bm b)$ is the basis-sampling distribution and $p(\bm r \mid \bm b)$ is the conditional outcome distribution, given that the measurement basis $\bm b$ is fixed. Therefore, $S_{\text{RM}}(\varrho)$ becomes a sum of two terms
\begin{equation}
    \label{eq:5}
    \begin{split}
        S_{\text{RM}}(\varrho)
        &= -\sum_{\bm{a}}
        p_{\text{RM}}(\bm{a})
        \log_2 p_{\text{RM}}(\bm{a}) \\
        &= S(\mathcal{B})
        + \mathbb{E}_{\bm{b}\sim \mathcal{B}}
        \left[ S_{\bm{b}}(\varrho) \right],
    \end{split}
\end{equation}
where $S(\mathcal{B}) = -\sum_{\bm{b}} q(\bm{b}) \log_2 q(\bm{b})$ is the classical entropy associated with the selection of random bases, and $S_{\bm{b}}(\varrho) = -\sum_{\bm{r}} p(\bm r \mid \bm b) \log_2 p(\bm r \mid \bm b)$ is the Shannon entropy of the quantum state measured in the basis $\bm{b}$. For uniformly random Pauli measurements across $N$ spins, $S(\mathcal{B}) = N \log_2 3$, a constant. This separates the classical randomness associated with selecting measurement bases in $S_{\text{RM}}(\varrho)$ from the inherent quantum randomness in measurement outcomes conditioned on those bases. 

Intuitively, by averaging the dispersion of the wave function over bases not necessarily aligned with the symmetries of the system, RME provides a less basis-dependent measure than entropy in a single fixed basis. 

\subsection{Data compression}
\label{methods:data-compression}
A source code maps the outcomes of a probabilistic source to finite symbol strings called codewords. Efficient codes assign shorter codewords to more probable outcomes. For instance, if the outcomes $(00,01,10,11)$ occur with probabilities $(\frac{1}{2},\frac{1}{4},\frac{1}{8},\frac{1}{8})$, assigning them the codewords $(0,10,110,111)$ reduces the average length per outcome from $2$ to $1.75$ bits. Representing data more compactly while allowing exact recovery is called lossless compression. This can provide a practical method for estimating the Shannon entropy of a source directly from its samples~\cite{chen2025zippingmanybodyquantumstates,PhysRevX.9.011031,PhysRevLett.125.170601,PhysRevE.103.062141,PhysRevLett.123.178102}.

Consider a string random variable $\bm{X}=(x_1,\ldots,x_N)$ drawn from a joint distribution $p(\bm{X})$, with each $x_i$ taking values in an alphabet $\mathcal{A}$. Let $l(X)$ be the length in bits of the codeword assigned to a sample $X \sim p(\bm X)$ by a uniquely decodable binary code. The average code length satisfies the following lower bound~\cite{CoverThomasDataCompression05}
\begin{equation}
\label{compression:1}
 S(\bm{X}) \leq \mathbb{E}_{X\sim p(\bm X)}\left[l(X)\right],
\end{equation}
where $S(\bm{X})$ is the Shannon entropy of the joint distribution in bits.
For a code that minimizes the expected length, the optimal codeword lengths $l^*(X)$ satisfy ~\cite{CoverThomasDataCompression05}
\begin{equation}
    \label{compression:2}
    \frac{S(\bm{X})}{N} \le \frac{1}{N}\mathbb{E}_{X\sim p(\bm X)}\left[l^*(X)\right] < \frac{S(\bm{X})}{N} + \frac{1}{N}.
\end{equation}
Thus, the optimal expected codeword length per symbol differs from the entropy density by less than $1/N$ bits. For a chosen lossless compressor, the compressed length of a string per symbol is called the computable information density (CID)~\cite{PhysRevX.9.011031}, which provides a proxy for the Shannon entropy per symbol.
For a randomized measurement shot $\bm a = (a_1, a_2, \dots, a_N)$, we use a normalized version of CID, following Ref.~\cite{chen2025zippingmanybodyquantumstates}
\begin{equation}
    \label{eq:12}
    \mathrm{CID}(\bm a)=\frac{l({\bm a})}{l({{\bm{a}_{\text{rnd}}})}},
\end{equation}
where $l(\cdot)$ denotes the compressed length in bits, and $\bm{a}_{\text{rnd}}$ is a random sequence of length $N$ whose symbols are drawn independently and uniformly from $\mathcal{A}$. Both sequences are compressed using the same compressor and settings.

For randomized Pauli outcomes of a state $\varrho$, each symbol labels a POVM outcome defined in Sec.~\ref{sec-RM}, so $|\mathcal{A}|=6$. We define 
\begin{equation}
    \label{eq:13}
    \mathbb{E}_{\mathrm{RM}}[\mathrm{CID}]
    := \sum_{\bm a} p_{\mathrm{RM}}(\bm a)\, \mathrm{CID}(\bm a) \log_2(6).
\end{equation}
According to Eq.~\eqref{compression:2}, using a compressor that is optimal for both measurement shots and uniformly random sequences, this quantity serves as a compression-based estimator of the state's RME per spin in bits, $S_{\mathrm{RM}}(\varrho)/N$.

\subsection{A proxy for RME from general-purpose compressors}
\label{sec:RME-algorithmic-compression}
In practice, the optimal code cannot be constructed without knowing the underlying probability distribution. Unlike model-based optimal codes, general-purpose compression algorithms do not require prior knowledge of the source distribution. Instead, they construct the encoding from patterns and symbol frequencies observed in the data. For instance, dictionary-based compressors such as Lempel--Ziv compression~\cite{1055714, 1055934} identify repeated patterns and replace later occurrences with references to earlier ones. Under appropriate assumptions, Lempel--Ziv coding is asymptotically optimal; its expected codeword length per symbol approaches the entropy rate, $\lim_{N\to\infty} S/N$, as $N\to\infty$~\cite{1055934}. 

In this work, we use two compressors, LZMA~\cite{LZMASDK} and bzip2~\cite{Seward2019Bzip2}, both available in the Python standard library (see Appendix~\ref{Appendix:intro-compression} for more details). We do not assume that these compressors are optimal, as they are designed to perform well on a wide range of data types and are not tailored to short strings over a small alphabet. In particular, for the finite strings considered here, the compressed lengths contain additional contributions from overhead and coding redundancy, which motivates the normalization in Eq.~\eqref{eq:12}.
Thus, we interpret the resulting $\mathbb{E}_{\mathrm{RM}}[\mathrm{CID}]$ as a proxy for RME, rather than an estimator of it. We also refer to this approach as \textit{ZIP compression}, after the widely used \texttt{zip} archiver.
In Sec.~\ref{sec:results}, we assess how well these readily available compressors can capture the behavior of RME across phase transitions. 

\subsection{Estimating RME using autoregressive models}
\label{sec:method-rnn}

We use an autoregressive model to learn the joint probability distribution $p_{\bm\theta}(\bm{a})$, where $\bm{a}=(a_1,\dots,a_N)$ is a randomized measurement shot and $\bm{\theta}$ denotes the trainable parameters. Given a dataset of measurement records $\{ \bm a\}$, one way we estimate the RME, the entropy of the measurement-outcome distribution, is by training a model on a subset of measurement shots (train set) and evaluating the cross-entropy below using the held-out shots (e.g., a validation set)  
\begin{equation}
    \label{eq:rnn_1}
    \widehat{S}_{\text{RM},\bm{\theta}} = -\mathbb{E}_{\bm{a}\sim p_{\text{RM}}}\bigl[\log_2 \, p_{\bm{\theta}}(\bm{a})\bigr],
\end{equation}
where $p_{\text{RM}}$ represents the true underlying probability distribution from which the experimental measurement shots are drawn. It upper-bounds the RME, with equality when $p_{\bm\theta}(\bm{a})$ and $p_{\text{RM}}$ match.
Alternatively, we train the model on all shots and evaluate $-\mathbb{E}_{{\bm{a}}\sim p_{\bm{\theta}}}[\log_2 p_{\bm{\theta}}(\bm{a})]$ using generated samples to estimate the model entropy. This equals the RME only if the learned distribution matches $p_{\mathrm{RM}}$; the two procedures converge to the same value in the large-data limit, provided that the model consistently learns that distribution. We applied both strategies, using the former for the results in Fig.~\ref{fig:fig-2} and the latter for those in Fig.~\ref{fig:fig-3}.

For the generative models, we use recurrent neural network (RNN) and transformer architectures. Both have been used to construct variational ansätze for quantum many-body states~\cite{PhysRevResearch.2.023358, PhysRevB.108.075152, 6ccd-wzhz, nh89-6jmf, PhysRevB.107.075147, Sprague2024, PhysRevLett.130.236401, PhysRevB.110.205147}, as well as to learn measurement data in quantum state tomography~\cite{Carrasquilla2019, PhysRevA.104.012401, Cha_2022, Bennewitz2022}. During training, the RNN processes each measurement shot sequentially, conditioning on earlier elements through its hidden state.
This enables it to model the joint probability distribution of the outcomes in an autoregressive manner $p_{\bm \theta}(\bm a)= \prod_{i=1}^N p_{\bm \theta} (a_i\mid \bm{a}_{<i})$, where $\bm{a}_{<i}=(a_1, \dots,a_{i-1})$. The transformer architecture, however, learns how elements at different sites connect via an attention mechanism~\cite{NIPS2017_3f5ee243}, a key component of today's large language models. In addition to the RNN, we use an autoregressive transformer to estimate RME. We train a single autoregressive transformer on measurement outcomes from ground states of the 1D TFIM across a range of transverse fields and system sizes (see Appendices~\ref{app:rnn_wvf} and~\ref{app:transformer_estimator} for details about the RNN and the transformer architectures).

\subsection{Arithmetic coding}
\label{sec:methods-AC}
Comparing entropy estimation using lossless compression (Sec.~\ref{sec:RME-algorithmic-compression}) and using generative models (Sec.~\ref{sec:method-rnn}), it is natural to ask whether these two approaches are related.
Delétang et al.~\cite{deletang2024language} showed that generative models and data compression methods are equivalent through an encoding scheme called arithmetic coding (AC)~\cite{Pasco1976SourceCA,10.1147/rd.282.0135}. Given the probability distribution $p_{\mathrm{RM}}$ of a source that generates a string $\bm{a} = (a_1, a_2, \dots, a_N)$, AC can encode $\bm{a}$ as a binary string of length approximately $-\log_2 p_{\mathrm{RM}}(\bm{a})$ bits, up to a negligible coding overhead. Consequently, a generative model with a trained distribution $p_{\bm{\theta}}(\bm{a})$ combined with AC gives a data compressor. It follows that the better the model matches the true distribution $p_{\mathrm{RM}}$, the closer the average compressed length ($-\mathbb{E}_{\bm a\sim p_{\mathrm{RM}}}[\log_2 p_{\bm \theta} (\bm a) ]$) is to the Shannon entropy. Thus, minimizing the cross-entropy with respect to the model parameters is equivalent to minimizing the expected lossless code length of the data (see Appendix~\ref{appendix:AC} for details on AC). In this context, the generative model should be able to output the conditional probability distribution $p_{\bm{\theta}}(a_i \mid \bm{a}_{<i})$ for each spin, given the measurements on all preceding spins $\bm{a}_{<i}$, which can be done easily using an autoregressive network architecture. 

\begin{figure*}[!t]
\centering
\includegraphics[width=\linewidth]{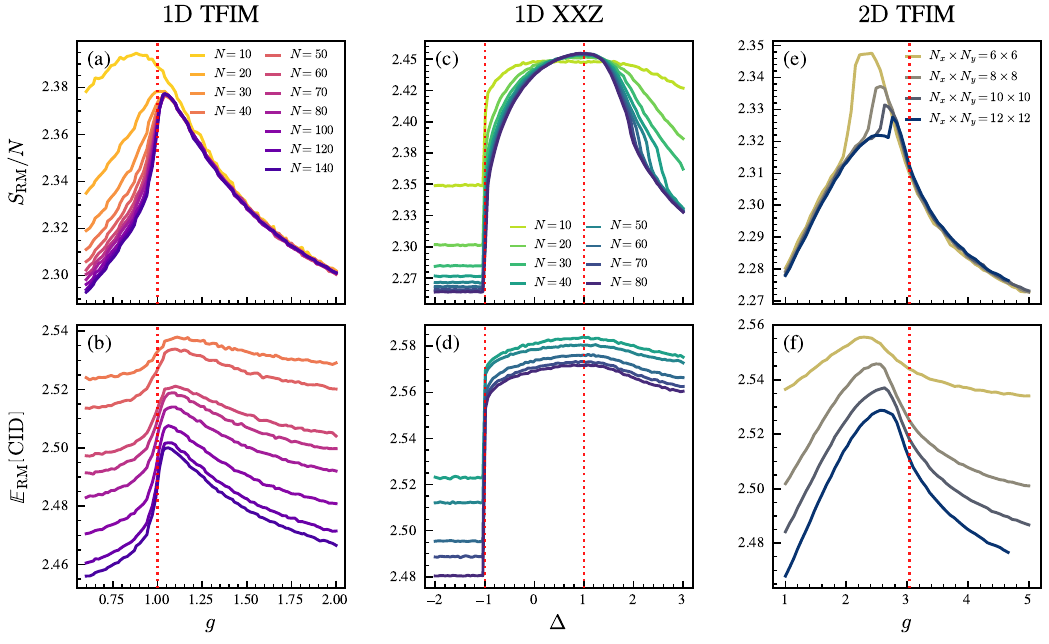}
\caption{\textbf{Signatures of quantum phase transitions in randomized measurement entropy (RME) and its compression-based proxy.} Upper panels (a), (c), and (e) show the RME per spin for different system sizes $N$ for (a) the 1D transverse-field Ising model (TFIM), (c) the 1D XXZ Heisenberg model, and (e) the 2D TFIM. We estimate RME using $3\times10^5$ measurement shots per data point for the 1D models and $5\times10^5$ shots for the 2D TFIM. Lower panels (b), (d), and (f) show the corresponding compression-based proxy for RME, obtained with general-purpose compressors. Vertical dotted lines indicate the quantum critical points. Results for $N\le30$ are omitted from panels (b) and (d) because the measurement strings are too short for reliable compression with LZMA.}
\label{fig:fig-1}
\end{figure*}

\subsection{Hamiltonians and data}
We study RME on the ground state of three Hamiltonians: the one- (1D) and two-dimensional (2D) TFIM and the one-dimensional XXZ Heisenberg model. Starting with the transverse-field Ising model (TFIM), whose Hamiltonian is
\begin{equation}
    \label{eq:6}
    \mathcal{H}_{\text{TFIM}} = -J\sum_{\langle i, j \rangle} Z_i Z_{j} - h\sum_i X_i\,, 
\end{equation}
we define the dimensionless transverse field as $g := h/J$. In the deep ferromagnetic limit ($g \rightarrow 0$), the ground state is a $\mathbb{Z}_2$-symmetric macroscopic superposition of the two fully polarized states. At the opposite extreme, $g \rightarrow \infty$, the system enters the paramagnetic phase where all spins align with the transverse field. In one dimension, the system has a second-order phase transition at $g_c=1$.
In the two-dimensional TFIM on a square lattice, the system undergoes a transition between the ferromagnetic and paramagnetic phases at $g_c = 3.044$~\cite{PhysRevE.66.066110}.

To study the ground-state RME as a function of $g$, we compute the ground state using the density matrix renormalization group (DMRG) algorithm. From its matrix product state (MPS) representation, we sample~\cite{PhysRevB.85.165146} a synthetic data set $\{\bm a^{(i)}\}_{i=1}^{n_s}$ of measurement outcomes in random Pauli bases, mimicking $n_s$ experimental measurement shots. In practice, we estimate the randomized measurement entropy through the sample mean 
\begin{equation}
    \label{sig-tfim-1}
    S_{\text{RM}} \approx  - \ \mathbb{E}_{\bm a \sim p_\text{RM}} \bigl[\log_2 p_{\text{RM}}({\bm{a}}) \bigr],
\end{equation}
where $p_{\text{RM}}({\bm{a}})$ is evaluated directly from the MPS. 
For the XXZ Heisenberg model, the Hamiltonian is simply
\begin{equation}
    \label{eq:11}
    \mathcal{H}_{\text{XXZ}} = \sum_i X_i X_{i+1} + Y_i Y_{i+1} + \Delta \; Z_i Z_{i+1}, 
\end{equation}
where $\Delta$ is the anisotropy parameter. At $\Delta=-1$ there is a first-order phase transition between the ferromagnetic phase and the gapless Luttinger liquid phase, and at $\Delta=+1$ there is the Berezinskii–Kosterlitz–Thouless (BKT) transition to the Néel phase.

\section{Results}
\label{sec:results}
\subsection{Signatures of Quantum Phase Transitions in RME}
\label{sec:result-alg-comprssn}
Our numerical results show that the RME per spin computed from exact measurement probabilities exhibits distinct signatures of quantum phase transitions. Fig.~\ref{fig:fig-1}(a,c,e) shows the RME for different system sizes as a function of the tuning parameter of each Hamiltonian.
More specifically, in the 1D TFIM, the RME per spin shows a sharp peak near the critical point. 
Since Shannon entropy quantifies uncertainty in a probability distribution, higher RME indicates a broader spread of measurement outcomes in randomized Pauli bases. Thus, the peak near criticality corresponds to a broader outcome distribution than in either the limiting product ($h \gg J$) or the GHZ-like ($h \ll J$) states.
In the 1D Heisenberg XXZ model, the RME per spin jumps at the first-order transition ($\Delta=-1$), while near the BKT transition ($\Delta=1$), it exhibits only a smooth maximum. Similarly to the 1D case, the RME per spin of the 2D TFIM shows a peak near its second-order phase transition. These results demonstrate that the classical information content of randomized measurement records is sensitive not only to the location of quantum phase transitions but also to the nature of the underlying ground-state reorganization.

In all Hamiltonians, the RME-per-spin curves collapse onto a single curve as system size increases, and the signatures of phase transitions become more pronounced. The convergence suggests that the leading contribution to the RME is extensive.

To put the RME values into perspective, consider a uniform distribution over the $6^N$ measurement outcomes, each occurring with probability $6^{-N}$. Samples of this distribution form an incompressible data set with $S_{\text{RM}}/N=\log_2 6\approx2.58$ bits per symbol. From this perspective, higher RME near the critical point suggests fewer statistical regularities in the measurement outcomes and less room for lossless compression.

Finally, we attribute the additional feature near the phase transition of the 2D TFIM to numerical limitations of the DMRG calculation. When the finite-size excitation gap of the Hamiltonian becomes smaller than the energy resolution attained by the DMRG calculation, the algorithm is expected to favor a symmetry-broken ground state with lower entanglement within the accessible accuracy~\cite{Jiang2012}. In Fig.~\ref{fig:fig-1}(e), this manifests as a crossover from a GHZ-like ground state to a symmetry-broken state as the transverse field is reduced within the ordered phase. This crossover reduces the uncertainty of randomized Pauli measurements involving the $Z$ basis and thereby causes the observed drop in RME. Consistent with the finite-size gap closing more rapidly for larger systems, the drop occurs at progressively larger transverse fields as the system size increases.

\subsection{CID using general-purpose compressors (ZIP compression)}
Using the lossless data compression approach introduced in Secs.~\ref{methods:data-compression} and~\ref{sec:RME-algorithmic-compression}, we find that $\mathbb{E}_{\mathrm{RM}}[\mathrm{CID}]$ signals the phase transitions in a similar way to RME, as shown in Fig.~\ref{fig:fig-1}(b,d,f). For the 1D Hamiltonians, we compute $\mathbb{E}_{\mathrm{RM}}[\mathrm{CID}]$ using Python's \texttt{lzma} module with default compression settings~\cite{python_lzma, LZMASDK}.

As the system size increases, compression becomes more effective and $\mathbb{E}_{\mathrm{RM}}[\mathrm{CID}]$ better reproduces the qualitative behavior of RME. 
This improvement is consistent with longer measurement strings allowing the compressor to identify and exploit more statistical regularities.

For the 1D Heisenberg XXZ model at $\Delta>-1$ (the Luttinger-liquid and Néel phases), however, LZMA achieves little compression relative to uniformly random strings [Fig.~\ref{fig:fig-1}(d)]. For $N=80$, the compressed size is approximately $99\%$ of that obtained for a uniformly random string of the same length. Consequently, $\mathbb{E}_{\mathrm{RM}}[\mathrm{CID}]$ does not closely reproduce the RME profile in this regime, although it still captures the maximum near the BKT transition at $\Delta=1$.

For the 2D TFIM, we obtain $\mathbb{E}_{\mathrm{RM}}[\mathrm{CID}]$ by first flattening each measurement shot into a one-dimensional string in snake order and then compressing it with bzip2 through Python's \texttt{bz2} module~\cite{Seward2019Bzip2}. In this case, bzip2 resolves the phase transition more clearly than LZMA.

\begin{figure*}[!t]
\centering
\includegraphics[width=\linewidth]{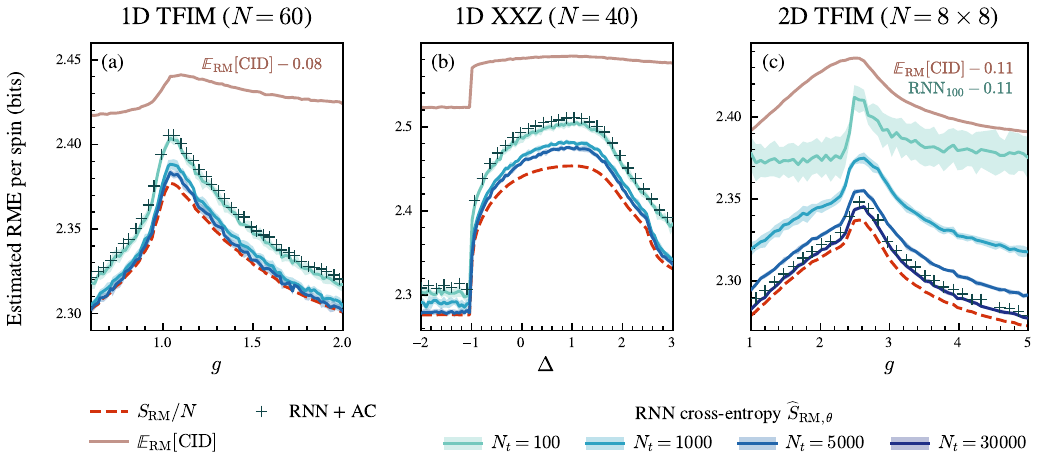}
\caption{\textbf{RME estimation using recurrent neural networks (RNNs).} Curve colors indicate the number of training shots $N_t$ (see legend). For each ground state, we train the RNN with $N_t$ measurement shots, then estimate the entropy from Eq.~\eqref{eq:rnn_1} using $5\times10^3$ measurement shots. The RNN estimates are averaged over nine independent runs. For comparison, we also show the compression-based proxy $\mathbb{E}_{\mathrm{RM}} [\mathrm{CID}]$ obtained using the general-purpose (ZIP) compression. For the 1D and 2D TFIM, the ZIP-compression curves, and in panel (c) also the $N_t=100$ RNN curve, are shifted vertically by the amounts indicated in the panels to allow a qualitative comparison with the other curves.}
\label{fig:fig-2}
\end{figure*}

\subsection{Generative-model estimates of RME}
As described in Sec.~\ref{sec:method-rnn}, we use RNNs to learn the randomized measurement distributions of the ground states at different values of the Hamiltonian parameters $g$ and $\Delta$. Fig.~\ref{fig:fig-2} shows the resulting cross-entropy estimates of RME per spin, $\widehat{S}_{\mathrm{RM},\bm{\theta}}/N$, for selected system sizes and for RNNs trained on different numbers of measurement shots $N_t$.

For the 1D models, RNNs trained on as few as $N_t=100$ shots reproduce the RME profile closely and follow its trend better than the ZIP-compression proxy (brown curves of $\mathbb{E}_{\mathrm{RM}}[\mathrm{CID}]$), especially for the XXZ model at $\Delta>-1$. This suggests that, for these Hamiltonians, even a rough approximation of the randomized Pauli measurement distribution (learned from $N_t=100$ shots) can capture enough of its statistical structure to reveal signatures of the quantum phase transitions.

For the 2D TFIM, a larger training set ($N_t=3\times10^4$) is needed to achieve accuracy comparable to that obtained for the 1D systems. Nevertheless, even with $N_t=100$ shots, the RNN estimate shows a signature near the phase transition.

Finally, we demonstrate the connection between generative modeling and lossless compression discussed in Sec.~\ref{sec:methods-AC}. Combining an RNN with arithmetic coding (AC) produces a lossless compressor whose code lengths are determined by the learned measurement probabilities, allowing us to estimate RME from the resulting average compressed length per spin. The resulting RNN--AC compression values are shown as ``+'' markers in Fig.~\ref{fig:fig-2}, using RNNs trained on $N_t=100$ shots for the 1D Hamiltonians and $N_t=3\times10^4$ shots for the 2D TFIM. These estimates closely agree with the RNN cross-entropy estimates, $\widehat{S}_{\mathrm{RM},\bm{\theta}}/N$, obtained from Eq.~\eqref{eq:rnn_1}, as expected from the relationship between arithmetic coding and cross-entropy.

\subsection{Conditional generative modeling of quantum measurement statistics across a phase diagram}
\label{sec:transformer}
Instead of learning the measurement statistics of each ground state, a conditional transformer can learn a family of measurement distributions parameterized by the Hamiltonian coupling and system size. We train a single transformer model $p_{\bm{\theta}}(\bm{a} \mid g, N)$, conditioned on the transverse field $g$ and system size $N$, to learn randomized measurement distributions across the phase diagram of the 1D TFIM. The learned conditional distribution can be used to estimate RME and, as discussed later in Sec.~\ref{sec:CFIvsQFI}, classical Fisher information. This approach follows the spirit of RydbergGPT~\cite{fitzek2024rydberggpt}, which uses parameter-conditioned transformers to model families of quantum systems. Specifically, we use an autoregressive transformer with a causal self-attention mask, which ensures that the probability for each spin depends only on the preceding spins. Technical details are provided in Appendix~\ref{app:transformer_estimator}.

\begin{figure}[!t]
    \centering
    \includegraphics[width=0.84\linewidth]{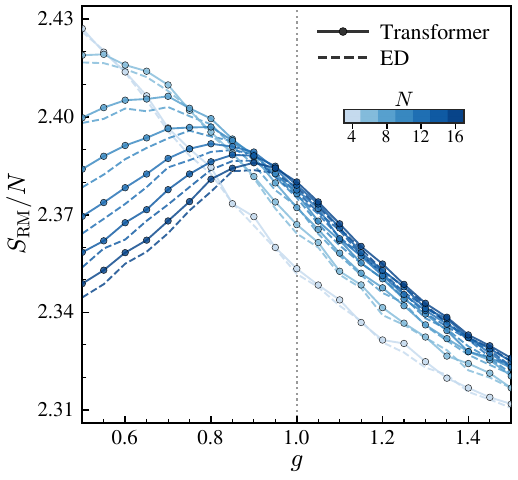}
    \caption{\textbf{A single transformer estimates RME across different transverse fields and system sizes.} RME per spin \(S_{\rm RM}/N\) estimated using an autoregressive transformer, compared with the exact diagonalization (ED) reference values for the 1D TFIM with \(N=4,6,\ldots,16\) spins. Each estimate uses $n_s=10^5$ shots. The small difference in peak positions compared with Fig.~\ref{fig:fig-1} is due to different boundary conditions: open boundaries here and periodic boundaries in Fig.~\ref{fig:fig-1}.}
    \label{fig:fig-3}
\end{figure}

Fig.~\ref{fig:fig-3} compares the resulting RME per spin, $\widehat{S}_{\mathrm{RM},\bm{\theta}}(g,N)/N$, with reference values obtained from exact diagonalization (ED). The autoregressive transformer closely reproduces the ED results for all system sizes and captures the increasingly pronounced peak near the TFIM critical point. For each evaluated pair $(g,N)$, we estimate the entropy of the learned distribution using Eq.~\eqref{eq:rnn_1}, with the expectation taken over $10^5$ samples drawn from the trained model $p_{\bm\theta}(\bm a\,|\,g,N)$ instead of $p_{\rm RM}$. The ED reference is estimated independently using the same number of randomized measurement samples drawn from the exact ground state.

In practice, to combine different system sizes in a single training dataset, we pad all measurement strings to a common length $N_{\max}=16$, ignoring padding symbols in the autoregressive probability expansion.
The training dataset contains $5\times10^5$ randomized measurement strings for every sampled pair $(g,N)$, with $N=4,6,\ldots,16$. We excluded selected transverse-field values from training and used them only to assess interpolation to unseen values of $g$.

Thus, a single transformer can learn measurement statistics across multiple system sizes and Hamiltonian parameters, without requiring a separate model for each ground state. From the perspective of language modeling as compression~\cite{deletang2024language}, the trained transformer also provides a conditional compressor for the whole family of TFIM measurement distributions indexed by $g$ and $N$.

\section{Connection to multipartite entanglement}\label{s:connection_to_entanglement}
We now establish rigorous connections between the Shannon entropy of randomized measurement outcomes and the entanglement structure of the underlying quantum state. Intuitively, in a pure state, entanglement makes the reduced states of subsystems mixed, which adds uncertainty to their measurement outcomes. This suggests a connection between entanglement and RME, which we formalize by deriving two lower bounds on RME for pure quantum states. The first bound relates RME to the entanglement that persists as individual spins are sequentially measured, while the second connects RME to multipartite concurrence, which characterizes entanglement across all bipartitions.

\begin{figure}[!t]
    \centering
    \includegraphics[width=0.9\linewidth]{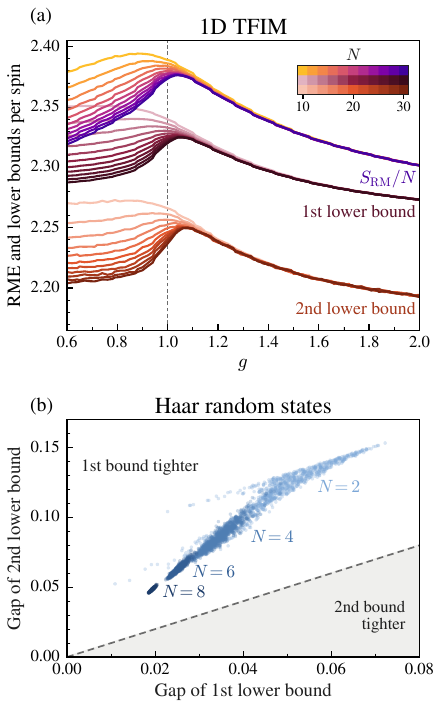}
    \caption{\textbf{Two lower bounds connect RME to multipartite entanglement.} (a) RME per spin, $S_{\mathrm{RM}}/N$, and its first and second lower bounds for the ground state of one-dimensional TFIM as a function of the transverse field $g$, for system sizes of $N=10,12,\dots,30$. (b) Gaps between the RME and each lower bound per spin ($\frac{S_{\mathrm{RM}}-S_{\mathrm{LB}}}{N}$) for pure Haar-random states of $N=2,4,6,$ and $8$ spins. Each point represents one of $1000$ randomly sampled states per system size $N$. Points above the dashed diagonal correspond to states for which the first lower bound is tighter.}
    \label{fig:fig-4}
\end{figure}
\subsection{First lower bound: entanglement persistence under sequential measurements}
\label{subsec:1st-lb}
The first bound follows from the chain rule for Shannon entropy, which decomposes the RME of the entire system into a sum of
averaged conditional single-qubit RMEs. Consider an $N$-spin pure state $\ket{\psi}$ whose spins are measured sequentially in randomized Pauli bases. At each step, we compute the entanglement between the first spin of the unmeasured subsystem and the rest. Averaging this entanglement over preceding measurement outcomes yields the following lower bound for RME (see Appendix~\ref{App:1st-lb} for the proof) 
\begin{equation}
    \label{1st-lb:3}
    S_{\mathrm{RM}}(\ket{\psi}) \geq N (\frac{2}{3} + \log_2 3) \; + \frac{1}{3}\sum_{i=1}^N \mathbb{E}_{\bm{a}_{<i}}\big[C^2\big(\varrho_{\mid\bm{a}_{<i}}^{(i)}\big)\big].
\end{equation}  
Here, $\varrho_{\mid\bm{a}_{<i}}^{(i)}$ is the reduced density matrix of spin $i$ conditioned on the measurement record $\bm{a}_{<i}$ of spins $1,\dots ,i-1$, and $C(\rho)=\sqrt{2[1-\mathrm{Tr(\rho^2)}]}$. Since the post-measurement state is pure at every step, $C\big(\varrho_{\mid\bm{a}_{<i}}^{(i)}\big)$ is the concurrence between spin $i$ and the remaining unmeasured spins, which quantifies their entanglement~\cite{PhysRevA.67.012307}. The first term in the bound is the minimum possible RME, attained by product states of Pauli eigenstates. The second term captures the entanglement that persists throughout the sequential measurement process, by summing the average squared concurrence between each spin and the remaining unmeasured spins.

Panel (a) of Fig.~\ref{fig:fig-4} shows this lower bound per spin (the curves labeled “1st lower bound” in the plot) across the phase diagram of the 1D TFIM, alongside the RME profiles. The lower bound curves follow a similar trend to the RME curves and peak near the critical point. This peak therefore indicates that the average entanglement between a spin and the unmeasured block is the largest near criticality.

\subsection{Second lower bound: multipartite concurrence}
The second bound relates RME to multipartite concurrence~\cite{PhysRevLett.93.230501}, an entanglement monotone that quantifies entanglement across all possible subsystems of a system. For pure states, it is given by
\begin{equation}
\label{lb:7}
    C_N(\ket{\psi}) = 2\sqrt{1-\frac{1}{2^N}\sum_{A\subseteq \{1,\dots,N\}}\operatorname{Tr}[\rho_A^2]},
\end{equation}
where $\rho_A$ is the reduced density matrix corresponding to subsystem $A$. The sum runs over all subsets $A$ of the $N$ spins. Despite the exponential complexity of evaluating Eq.~\eqref{lb:7}, this quantity can be obtained through a local randomized measurement protocol~\cite{PhysRevA.107.042406, PhysRevA.110.012454}. Specifically, it can also be inferred from randomized Pauli measurements and used to derive another lower bound on RME (see Appendix~\ref{App:2nd-lb} for the proof)
\begin{equation}
    \begin{split}
    \label{lb:10}
    & S_{\text{RM}}(\ket{\psi}) \ge -\log_2{\big[\sum_{\bm a} p^2_{\text{RM}}(\bm a)\big]}\\
    & = N \log_2(\frac{9}{2}) - \log_2 \Big(1 - \frac{C_N^2(\ket{\psi})}{4} \Big).
    \end{split}
\end{equation}
This lower bound per spin, labeled as ``2nd lower bound'' in panel (a) of Fig.~\ref{fig:fig-4}, behaves similarly to the RME and the first lower bound for one-dimensional TFIM, though it is looser. In panel (b), we compare the two lower bounds’ gaps from the RME for pure Haar-random states of small system sizes. The concentration of points in the upper half of the plot shows that the first lower bound is tighter than the second for all sampled states.
 
Studies of entanglement measures in many-body ground states show that they can signal certain phase transitions through kinks, cusps, jumps, maxima, or divergent derivatives~\cite{Osterloh2002,PhysRevA.66.032110, PhysRevB.82.155120, PhysRevA.93.062341, Li_2024, braiorr2015numerical,PhysRevA.81.032304}. In our case, the two lower bounds depend on entanglement among subsystems, suggesting that changes in the ground-state entanglement structure contribute to the observed variation in RME. Interestingly, the RME exhibits a very similar trend to the concurrence of formation~\cite{PhysRevLett.80.2245} computed for two adjacent spins across the phase diagrams of the TFIM and XXZ Hamiltonians in Ref.~\cite{braiorr2015numerical}. 

\subsection{RME as a pure-state separability criterion}
\label{sec:sep-RME-upper-bound}

The connection between RME and entanglement also allows us to use RME to certify entanglement in pure quantum states.
Specifically, the RME per spin of any pure product state is bounded from above by approximately $2.33$ bits (see Appendix~\ref{app:upper-bound} for the exact expression and proof). Consequently, any pure state exceeding this threshold must be entangled, although states below it may also be entangled. Unlike other approaches based on estimating a specific entanglement measure, the criterion relies only on the Shannon entropy of the measurement distribution.

\begin{figure}[t!]
    \centering
    \includegraphics[width=\linewidth]{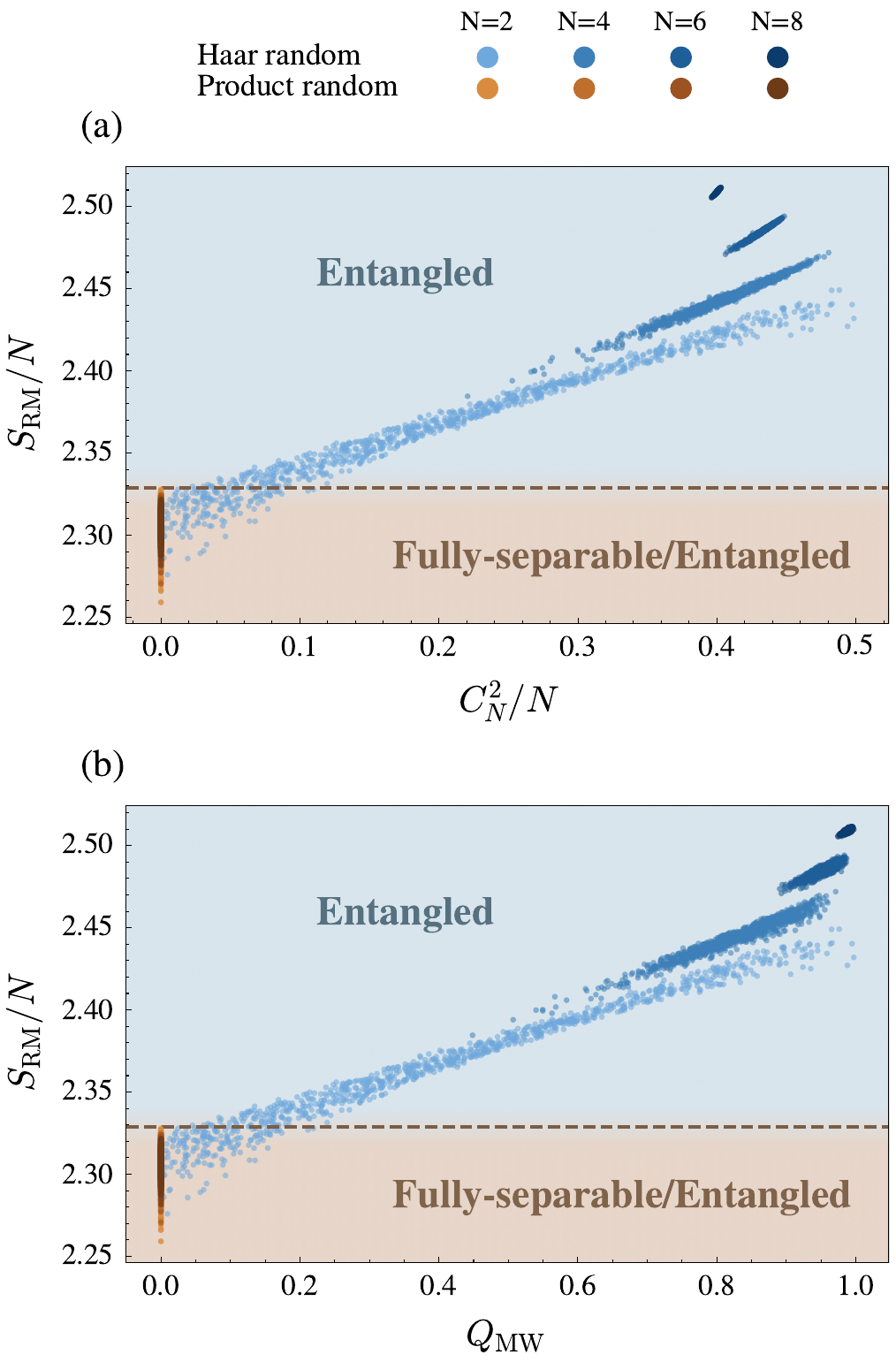}
    \caption{\textbf{RME can certify entanglement in pure quantum states.} RME per spin versus (a) the squared multipartite concurrence per spin and (b) the Meyer--Wallach measure, for Haar-random states (blue) and random product states (orange) of $N=2,4,6,8$ spins. Dashed lines indicate the upper bound on the RME per spin for pure product states, approximately $2.33$ bits.  Pure states in the blue region violate this bound and are therefore entangled; below it, a pure state may be either a product state or entangled. All quantities are computed exactly for $1000$ randomly drawn states per system size and ensemble.}
    \label{fig:fig-5}
\end{figure}

To illustrate this criterion, Fig.~\ref{fig:fig-5} compares RME per spin with two entanglement measures for Haar-random pure states from Fig.~\ref{fig:fig-4}: the multipartite concurrence $C_N$, defined in Eq.~\eqref{lb:7} in panel (a), and the Meyer--Wallach measure~\cite{10.1063/1.1497700},
$Q_{\mathrm{MW}}(\ket{\psi})=\frac{2}{N}\sum_{i=1}^N(1-\operatorname{Tr}[\rho_i^2])$, in panel (b).
Unlike multipartite concurrence, which accounts for entanglement across all possible subsets of qubits, the Meyer--Wallach measure depends only on the purities of the single-qubit reduced density matrices. We also include random pure product states, for which both measures vanish. As expected, their RME remains below the threshold (dashed lines), while states above it are necessarily entangled.

In addition, classical mutual information obtained from local informationally complete measurements, such as randomized Pauli measurements, provides a bipartite separability criterion for pure states (see Appendix~\ref{appendix:mutual-information}).

\section{Classical Fisher information of randomized Pauli measurements}
\label{sec:CFIvsQFI}
Given a probability distribution $p(X \mid\lambda)$ that depends on a
continuous scalar parameter $\lambda$, the classical Fisher information
quantifies how sensitive the distribution is to changes in $\lambda$
and is defined by
\begin{equation}
    \label{Fisher:eq-1}
    F_c(\lambda) = \sum_X p(X \mid \lambda) \left[ \partial_\lambda\log p(X \mid \lambda) \right]^2.
\end{equation}
For a quantum state $\varrho_\lambda$, a POVM $\mathcal{M}=\{M_X\}$ generates the outcome probabilities $p_{(\mathcal{M})}(X \mid \lambda) =\mathrm{Tr}[\varrho_\lambda M_X]$, so the resulting classical Fisher information $F_c^{(\mathcal{M})}$ depends on the measurement. The quantum Fisher information is obtained by maximizing this quantity over all quantum measurements~\cite{BraunsteinCaves1994}
\begin{equation}
    \label{Fisher:eq-2}
    F_Q(\lambda) = \max_{\mathcal{M}} F_c^{(\mathcal{M})}(\lambda).
\end{equation}
At each fixed parameter value $\lambda$, this maximum can be attained by a projective measurement in an optimal basis, although the optimal basis generally varies with $\lambda$. Thus, the quantum Fisher information characterizes the greatest sensitivity accessible through measurements of the quantum state. For pure states, $F_Q=4\chi_F$, where the fidelity susceptibility $\chi_F$ is an established diagnostic of different quantum phase transitions that diverges at many critical points~\cite{BraunsteinCaves1994,PhysRevA.78.042105,Gu2010Fidelity}. 

\begin{figure}
    \centering
    \includegraphics[width=\linewidth]{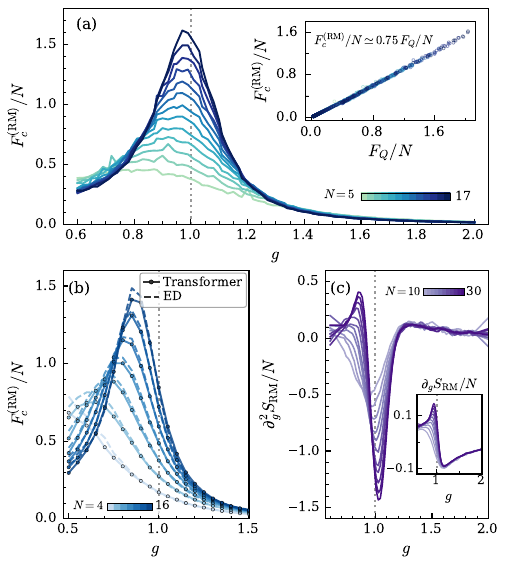}
    \caption{\textbf{Randomized Pauli measurements reveal quantum criticality through classical Fisher information.} (a) Randomized-measurement classical Fisher information per spin, $F_c^{(\mathrm{RM})}/N$, versus transverse field $g$, for $N=5,\dots,17$, estimated using $10^4$ measurement shots per field and system size. The inset compares classical and quantum Fisher information, showing their proportionality. (b) Transformer estimates (solid lines with markers) compared with exact-diagonalization estimates (dashed lines) for $N=4,6,\ldots,16$. (c) Second derivative of the RME per spin, $\partial_g^2 S_{\mathrm{RM}}/N$, for $N=10,12,\ldots,30$; the inset shows the corresponding first derivative. The Shannon entropy $S_{\mathrm{RM}}$ is computed with the natural logarithm. Darker shades indicate larger systems, and vertical gray lines mark the critical point $g_c=1$. }
    \label{fig:fig-6}
\end{figure}

In general, a given IC-POVM need not be an optimal measurement that attains the quantum Fisher information; however, because it is informationally complete, its outcome distribution is sensitive to changes of the state. Accordingly, we investigate the classical Fisher information of randomized Pauli measurements, $F_c^{(\mathrm{RM})}$, for the ground state of the 1D TFIM as we vary the transverse field $g$. We find that $F_c^{(\mathrm{RM})}(g)$ peaks at the critical point, and the peak grows with system size, as shown in Fig.~\ref{fig:fig-6}(a). 
For the TFIM, we can benchmark $F_c^{(\mathrm{RM})}$ against $F_Q$, since a measurement in the computational basis is optimal. This holds because the ground state has non-negative amplitudes in the computational basis, as TFIM Hamiltonian is stoquastic~\cite{doi:10.1137/08072689X}. Thus, the classical Fisher information of the computational-basis distribution equals $4\chi_F$.
The inset plots $F_c^{(\mathrm{RM})}$ versus the quantum Fisher information $F_Q$ for all $(g,N)$ pairs, showing that $F_c^{(\mathrm{RM})} \approx 0.75\,F_Q$, almost independent of $g$ and $N$. For other Hamiltonians, $F_c^{(\mathrm{RM})}$ and $F_Q$ need not be proportional. In contrast, for randomized measurements associated with the Haar-random unitary ensemble, $F_c^{(\mathrm{Haar})}=\frac{1}{2}F_Q$ for any pure quantum state~\cite{lu2026quantumfisherinformationmatrix}.

According to Eq.~\eqref{Fisher:eq-2}, $F_c^{(\mathrm{RM})}$ is a lower bound for $F_Q$; thus, a divergence of $F_{c}^{(\mathrm{RM})}$ implies a divergence of the quantum Fisher information. Therefore, $F_c^{(\mathrm{RM})}$ is a potential complementary diagnostic of abrupt changes in the ground state as the Hamiltonian control parameter varies, including for states whose optimal measurement basis is not known. In practice, the classical Fisher information of randomized measurements can be readily computed using the same transformer model employed in Sec.~\ref{sec:transformer}, as shown in Fig.~\ref{fig:fig-6}(b). The transformer estimates of $F_c^{(\mathrm{RM})}$, in which $\partial_g \log p_{\mathrm{RM}}(g)$ is computed via automatic differentiation (see Appendix~\ref{app:transformer_estimator} for details), closely track those obtained by ED using finite differences.

Finally, classical Fisher information is directly related to the curvature of RME: $\partial^2_g S_{\mathrm{RM}} = -F_c^{(\mathrm{RM})} - \sum_{\bm a} \partial^2_g p_{\mathrm{RM}}(\bm a) \, \log p_{\mathrm{RM}}(\bm a)$. Fig.~\ref{fig:fig-6}(c) shows that for the 1D TFIM, $\partial^2_g S_{\mathrm{RM}}/N$ develops a pronounced negative peak near the critical point, growing with the system size. The peak in $F_c^{(\mathrm{RM})}$ contributes to $\partial^2_g S_{\mathrm{RM}}$ and sharpens the peak in the RME [Fig.~\ref{fig:fig-1}(a)], providing a connection between the sensitivity of randomized measurement probabilities and the critical behavior of RME.

\section{Conclusion and Discussion}

In this paper, we explored how the physical properties of ground states of quantum many-body Hamiltonians are reflected in the classical information content of their randomized Pauli measurement records, as quantified by the RME. The emergence of peaks and discontinuities in RME across quantum phase transitions demonstrates that signatures of critical behavior are directly encoded in the statistical structure of the randomized measurement records, without the need to identify an appropriate order parameter beforehand. 

To understand the origin of this behavior, we derived two lower bounds tying RME to entanglement content within the quantum state, suggesting that well-understood variations in the entanglement structure near a critical point are reflected in RME. We further showed that the RME of pure states can witness entangled states, distinguishing them from fully separable states when the RME exceeds the product-state threshold.  

To estimate RME directly from measurement data, we explored two methods, one based on general-purpose lossless compression algorithms and the other on generative neural networks.
While the compression algorithms capture qualitative signatures of phase transitions, generative models provide more accurate RME estimates. We also demonstrated that a single parameter-conditioned transformer can learn measurement distributions across different Hamiltonian parameters and system sizes, enabling the estimation of both RME and classical Fisher information associated with the randomized measurement records of the state, as a complementary quantity to the Shannon entropy for detecting changes in the measurement distribution. We further showed how arithmetic coding provides a unified information-theoretic framework for both approaches to entropy estimation.

Together, these findings suggest that RME can serve as a practical diagnostic of quantum many-body systems and their phase transitions, particularly in experiments that already collect randomized measurement outcomes. Notably, qualitative signatures of phase transitions can be detected using as few as $100$ measurement shots in our examples, although accurate entropy estimation generally requires larger datasets.

Several questions remain open. While our entanglement bounds suggest that changes in entanglement structure contribute to the behavior of RME near criticality, the extent to which different forms of entanglement produce distinguishable signatures remains unclear. More broadly, the similarities between RME and well-established entanglement measures, such as negativity and concurrence of formation (both obtained from the reduced density matrix of two adjacent spins in the ground state)~\cite{braiorr2015numerical}, suggest that classical information-theoretic quantities provide a complementary perspective on the organization of quantum correlations in many-body systems. It would be particularly interesting to investigate whether RME exhibits universal scaling behavior near quantum critical points and whether it can reveal dynamical or measurement-induced phase transitions~\cite{PhysRevX.9.031009}.

Finally, our entanglement bounds and separability criterion apply to pure states. For mixed states, we expect classical correlations as well as quantum correlations to be imprinted on the statistical distribution of the measurement data, potentially obscuring the signatures in RME identified here. Although we expect RME features to survive for states with high purity, it would be interesting to look for a corrected quantity that is sensitive only to quantum correlations.

We hope this work encourages further study of randomized measurement statistics through classical information-theoretic measures, both to better understand the properties of quantum many-body systems encoded in these statistics and to develop efficient methods for extracting them.

\begin{acknowledgments}
We would like to thank Adrián Pérez-Salinas for many insightful discussions. JC and ZF acknowledge support from Google through an unrestricted research gift for the project ``Learning many-body quantum states and processes''. 
AD acknowledges support from the Dutch National Growth Fund (NGF), as part of the Quantum Delta NL programme and the Top Talent award.
\end{acknowledgments}

\section*{AI usage disclosure}

We used generative AI tools (ChatGPT and Claude) for grammar checking and polishing the manuscript, and for reviewing and organizing the code accompanying this work. The code implementing the Transformer-based entropy estimation method was generated entirely using GPT-5.5 under our guidance. Additionally, we used ChatGPT to assist with mathematical derivations. We critically reviewed and validated all AI-generated outputs, including code and mathematical derivations, and we take full responsibility for the scientific content and conclusions of this work.\\

\section*{Data and code availability}

The data that support the findings of this article and the code used in this study are publicly available at Ref.~\cite{Farahmand2026code}.

\bibliographystyle{apsrev4-2}
\bibliography{refs}

@misc{Farahmand2026code,
  author       = {Farahmand, Zahra and Togni, Nicola and Dawid, Anna and Carrasquilla, Juan},
  title        = {Code for ``{C}ompressibility of randomized quantum measurement records reveals entanglement and criticality''},
  year         = {2026},
  howpublished = {\url{https://github.com/Z-Farahmand/compressibility-randomized-measurement}},
  note         = {{G}itHub repository}
}

@article{doi:10.1137/08072689X,
author = {Bravyi, Sergey and Terhal, Barbara},
title = {Complexity of Stoquastic Frustration-Free Hamiltonians},
journal = {SIAM Journal on Computing},
volume = {39},
number = {4},
pages = {1462-1485},
year = {2010},
doi = {10.1137/08072689X},
URL = {https://doi.org/10.1137/08072689X}
}

@article{PhysRevLett.129.220502,
  title = {Optimizing Shadow Tomography with Generalized Measurements},
  author = {Nguyen, H. Chau and B{\"o}nsel, Jan Lennart and Steinberg, Jonathan and G{\"u}hne, Otfried},
  journal = {Phys. Rev. Lett.},
  volume = {129},
  issue = {22},
  pages = {220502},
  numpages = {6},
  year = {2022},
  month = {Nov},
  publisher = {American Physical Society},
  doi = {10.1103/PhysRevLett.129.220502},
  url = {https://link.aps.org/doi/10.1103/PhysRevLett.129.220502}
}

@article{Guta_2020,
doi = {10.1088/1751-8121/ab8111},
url = {https://doi.org/10.1088/1751-8121/ab8111},
year = {2020},
month = {apr},
publisher = {IOP Publishing},
volume = {53},
number = {20},
pages = {204001},
author = {Guţă, M and Kahn, J and Kueng, R and Tropp, J A},
title = {Fast state tomography with optimal error bounds},
journal = {Journal of Physics A: Mathematical and Theoretical}
}

@misc{paini2019approximatedescriptionquantumstates,
      title={An approximate description of quantum states}, 
      author={Marco Paini and Amir Kalev},
      year={2019},
      eprint={1910.10543},
      archivePrefix={arXiv},
      primaryClass={quant-ph},
      url={https://arxiv.org/abs/1910.10543}, 
}

@article{annurev-conmatphys-031119-050651,
   author = "Torlai, Giacomo and Melko, Roger G.",
   title = "Machine-Learning Quantum States in the NISQ Era", 
   journal= "Annual Review of Condensed Matter Physics",
   year = "2020",
   volume = "11",
   number = "Volume 11, 2020",
   pages = "325-344",
   doi = "https://doi.org/10.1146/annurev-conmatphys-031119-050651",
   url = "https://www.annualreviews.org/content/journals/10.1146/annurev-conmatphys-031119-050651",
   publisher = "Annual Reviews",
   issn = "1947-5462",
   type = "Journal Article",
  }

@article{PRXQuantum.2.020348,
  title = {Efficient Quantum State Sample Tomography with Basis-Dependent Neural Networks},
  author = {Smith, Alistair W. R. and Gray, Johnnie and Kim, M. S.},
  journal = {PRX Quantum},
  volume = {2},
  issue = {2},
  pages = {020348},
  numpages = {15},
  year = {2021},
  month = {Jun},
  publisher = {American Physical Society},
  doi = {10.1103/PRXQuantum.2.020348},
  url = {https://link.aps.org/doi/10.1103/PRXQuantum.2.020348}
}

@article{Cha_2022,
  title     = {Attention-based quantum tomography},
  author    = {Cha, Peter and Ginsparg, Paul and Wu, Felix and Carrasquilla, Juan and McMahon, Peter L. and Kim, Eun-Ah},
  journal   = {Machine Learning: Science and Technology},
  volume    = {3},
  number    = {1},
  pages     = {01LT01},
  year      = {2022},
  publisher = {IOP Publishing},
  doi       = {10.1088/2632-2153/ac362b},
  eprint    = {2006.12469},
  archivePrefix = {arXiv}
}

@Article{Schmale2022,
author={Schmale, Tobias
and Reh, Moritz
and G{\"a}rttner, Martin},
title={Efficient quantum state tomography with convolutional neural networks},
journal={npj Quantum Information},
year={2022},
month={Sep},
day={23},
volume={8},
number={1},
pages={115},
issn={2056-6387},
doi={10.1038/s41534-022-00621-4},
url={https://doi.org/10.1038/s41534-022-00621-4}
}

@article{Lange2023adaptivequantum,
  doi = {10.22331/q-2023-10-09-1129},
  url = {https://doi.org/10.22331/q-2023-10-09-1129},
  title = {Adaptive {Q}uantum {S}tate {T}omography with {A}ctive {L}earning},
  author = {Lange, Hannah and Kebri{\v{c}}, Matja{\v{z}} and Buser, Maximilian and Schollw{\"{o}}ck, Ulrich and Grusdt, Fabian and Bohrdt, Annabelle},
  journal = {{Quantum}},
  issn = {2521-327X},
  publisher = {{Verein zur F{\"{o}}rderung des Open Access Publizierens in den Quantenwissenschaften}},
  volume = {7},
  pages = {1129},
  month = oct,
  year = {2023}
}

@article{PhysRevA.78.042105,
  title = {Quantum criticality as a resource for quantum estimation},
  author = {Zanardi, Paolo and Paris, Matteo G. A. and Campos Venuti, Lorenzo},
  journal = {Phys. Rev. A},
  volume = {78},
  issue = {4},
  pages = {042105},
  numpages = {7},
  year = {2008},
  month = {Oct},
  publisher = {American Physical Society},
  doi = {10.1103/PhysRevA.78.042105},
  url = {https://link.aps.org/doi/10.1103/PhysRevA.78.042105}
}

@article{BraunsteinCaves1994,
  title = {Statistical distance and the geometry of quantum states},
  author = {Braunstein, Samuel L. and Caves, Carlton M.},
  journal = {Phys. Rev. Lett.},
  volume = {72},
  issue = {22},
  pages = {3439--3443},
  numpages = {0},
  year = {1994},
  month = {May},
  publisher = {American Physical Society},
  doi = {10.1103/PhysRevLett.72.3439},
  url = {https://link.aps.org/doi/10.1103/PhysRevLett.72.3439}
}

@ARTICLE{286191,
  author={Wyner, A.D. and Ziv, J.},
  journal={Proceedings of the IEEE}, 
  title={The sliding-window Lempel-Ziv algorithm is asymptotically optimal}, 
  year={1994},
  volume={82},
  number={6},
  pages={872-877},
  doi={10.1109/5.286191}}

@ARTICLE{1055714,
  author={Ziv, J. and Lempel, A.},
  journal={IEEE Transactions on Information Theory}, 
  title={A universal algorithm for sequential data compression}, 
  year={1977},
  volume={23},
  number={3},
  pages={337-343},
  doi={10.1109/TIT.1977.1055714}}

@article{PhysRevX.9.031009,
  title = {Measurement-Induced Phase Transitions in the Dynamics of Entanglement},
  author = {Skinner, Brian and Ruhman, Jonathan and Nahum, Adam},
  journal = {Phys. Rev. X},
  volume = {9},
  issue = {3},
  pages = {031009},
  numpages = {21},
  year = {2019},
  month = {Jul},
  publisher = {American Physical Society},
  doi = {10.1103/PhysRevX.9.031009},
  url = {https://link.aps.org/doi/10.1103/PhysRevX.9.031009}
}

@article{Gu2010Fidelity,
  author  = {Gu, Shi-Jian},
  title   = {Fidelity approach to quantum phase transitions},
  journal = {International Journal of Modern Physics B},
  year    = {2010},
  volume  = {24},
  number  = {23},
  pages   = {4371--4458},
  doi     = {10.1142/S0217979210056335}
}

@article{PhysRevA.67.012307,
  title = {Concurrence-based entanglement measures for isotropic states},
  author = {Rungta, Pranaw and Caves, Carlton M.},
  journal = {Phys. Rev. A},
  volume = {67},
  issue = {1},
  pages = {012307},
  numpages = {9},
  year = {2003},
  month = {Jan},
  publisher = {American Physical Society},
  doi = {10.1103/PhysRevA.67.012307},
  url = {https://link.aps.org/doi/10.1103/PhysRevA.67.012307}
}

@Article{Bennewitz2022,
author={Bennewitz, Elizabeth R.
and Hopfmueller, Florian
and Kulchytskyy, Bohdan
and Carrasquilla, Juan
and Ronagh, Pooya},
title={Neural Error Mitigation of Near-Term Quantum Simulations},
journal={Nature Machine Intelligence},
year={2022},
month={Jul},
day={01},
volume={4},
number={7},
pages={618-624},
issn={2522-5839},
doi={10.1038/s42256-022-00509-0},
url={https://doi.org/10.1038/s42256-022-00509-0}
}

@article{PhysRevA.104.012401,
  title = {U(1)-symmetric recurrent neural networks for quantum state reconstruction},
  author = {Morawetz, Stewart and De Vlugt, Isaac J. S. and Carrasquilla, Juan and Melko, Roger G.},
  journal = {Phys. Rev. A},
  volume = {104},
  issue = {1},
  pages = {012401},
  numpages = {9},
  year = {2021},
  month = {Jul},
  publisher = {American Physical Society},
  doi = {10.1103/PhysRevA.104.012401},
  url = {https://link.aps.org/doi/10.1103/PhysRevA.104.012401}
}

@article{PhysRevB.110.205147,
  title = {Transformer wave function for quantum long-range models},
  author = {Roca-Jerat, Sebasti{\'a}n and Gallego, Manuel and Luis, Fernando and Carrete, Jes{\'u}s and Zueco, David},
  journal = {Phys. Rev. B},
  volume = {110},
  issue = {20},
  pages = {205147},
  numpages = {13},
  year = {2024},
  month = {Nov},
  publisher = {American Physical Society},
  doi = {10.1103/PhysRevB.110.205147},
  url = {https://link.aps.org/doi/10.1103/PhysRevB.110.205147}
}

@article{PhysRevLett.130.236401,
  title = {Transformer Variational Wave Functions for Frustrated Quantum Spin Systems},
  author = {Viteritti, Luciano Loris and Rende, Riccardo and Becca, Federico},
  journal = {Phys. Rev. Lett.},
  volume = {130},
  issue = {23},
  pages = {236401},
  numpages = {6},
  year = {2023},
  month = {Jun},
  publisher = {American Physical Society},
  doi = {10.1103/PhysRevLett.130.236401},
  url = {https://link.aps.org/doi/10.1103/PhysRevLett.130.236401}
}

@Article{Sprague2024,
author={Sprague, Kyle
and Czischek, Stefanie},
title={Variational Monte Carlo with large patched transformers},
journal={Communications Physics},
year={2024},
month={Mar},
day={11},
volume={7},
number={1},
pages={90},
issn={2399-3650},
doi={10.1038/s42005-024-01584-y},
url={https://doi.org/10.1038/s42005-024-01584-y}
}

@article{PhysRevB.107.075147,
  title = {Transformer quantum state: A multipurpose model for quantum many-body problems},
  author = {Zhang, Yuan-Hang and Di Ventra, Massimiliano},
  journal = {Phys. Rev. B},
  volume = {107},
  issue = {7},
  pages = {075147},
  numpages = {11},
  year = {2023},
  month = {Feb},
  publisher = {American Physical Society},
  doi = {10.1103/PhysRevB.107.075147},
  url = {https://link.aps.org/doi/10.1103/PhysRevB.107.075147}
}

@article{nh89-6jmf,
  title = {Leveraging recurrence in neural network wavefunctions for large-scale simulations of Heisenberg antiferromagnets on the triangular lattice},
  author = {Moss, M. Schuyler and Wiersema, Roeland and Hibat-Allah, Mohamed and Carrasquilla, Juan and Melko, Roger G.},
  journal = {Phys. Rev. B},
  volume = {112},
  issue = {13},
  pages = {134449},
  numpages = {21},
  year = {2025},
  month = {Oct},
  publisher = {American Physical Society},
  doi = {10.1103/nh89-6jmf},
  url = {https://link.aps.org/doi/10.1103/nh89-6jmf}
}

@article{PhysRevB.108.075152,
  title = {Investigating topological order using recurrent neural networks},
  author = {Hibat-Allah, Mohamed and Melko, Roger G. and Carrasquilla, Juan},
  journal = {Phys. Rev. B},
  volume = {108},
  issue = {7},
  pages = {075152},
  numpages = {12},
  year = {2023},
  month = {Aug},
  publisher = {American Physical Society},
  doi = {10.1103/PhysRevB.108.075152},
  url = {https://link.aps.org/doi/10.1103/PhysRevB.108.075152}
}

@article{PhysRevResearch.5.013082,
  title = {Unsupervised interpretable learning of phases from many-qubit systems},
  author = {Sadoune, Nicolas and Giudici, Giuliano and Liu, Ke and Pollet, Lode},
  journal = {Phys. Rev. Res.},
  volume = {5},
  issue = {1},
  pages = {013082},
  numpages = {9},
  year = {2023},
  month = {Feb},
  publisher = {American Physical Society},
  doi = {10.1103/PhysRevResearch.5.013082},
  url = {https://link.aps.org/doi/10.1103/PhysRevResearch.5.013082}
}

@article{10.1063/1.1497700,
    author = {Meyer, David A. and Wallach, Nolan R.},
    title = {Global entanglement in multiparticle systems},
    journal = {Journal of Mathematical Physics},
    volume = {43},
    number = {9},
    pages = {4273-4278},
    year = {2002},
    month = {09},
    issn = {0022-2488},
    doi = {10.1063/1.1497700},
    url = {https://doi.org/10.1063/1.1497700}
}

@article{PhysRevLett.93.230501,
  title = {Decoherence and Multipartite Entanglement},
  author = {Carvalho, Andr{\'e} R. R. and Mintert, Florian and Buchleitner, Andreas},
  journal = {Phys. Rev. Lett.},
  volume = {93},
  issue = {23},
  pages = {230501},
  numpages = {4},
  year = {2004},
  month = {Dec},
  publisher = {American Physical Society},
  doi = {10.1103/PhysRevLett.93.230501},
  url = {https://link.aps.org/doi/10.1103/PhysRevLett.93.230501}
}

@misc{python_lzma,
  author       = {{Python Software Foundation}},
  title        = {{lzma} --- Compression using the {LZMA} algorithm},
  howpublished = {Python documentation},
  url          = {https://docs.python.org/3/library/lzma.html},
  urldate      = {2026-10-04},
  note         = {Python standard-library module}
}

@article{PhysRevE.91.023306,
  title = {Analysis of the phase transition in the two-dimensional Ising ferromagnet using a Lempel-Ziv string-parsing scheme and black-box data-compression utilities},
  author = {Melchert, O. and Hartmann, A. K.},
  journal = {Phys. Rev. E},
  volume = {91},
  issue = {2},
  pages = {023306},
  numpages = {11},
  year = {2015},
  month = {Feb},
  publisher = {American Physical Society},
  doi = {10.1103/PhysRevE.91.023306},
  url = {https://link.aps.org/doi/10.1103/PhysRevE.91.023306}
}

@article{PhysRevB.98.205136,
  title = {Quantum Zeno effect and the many-body entanglement transition},
  author = {Li, Yaodong and Chen, Xiao and Fisher, Matthew P. A.},
  journal = {Phys. Rev. B},
  volume = {98},
  issue = {20},
  pages = {205136},
  numpages = {9},
  year = {2018},
  month = {Nov},
  publisher = {American Physical Society},
  doi = {10.1103/PhysRevB.98.205136},
  url = {https://link.aps.org/doi/10.1103/PhysRevB.98.205136}
}

@article{PhysRevA.65.032314,
  title = {Computable measure of entanglement},
  author = {Vidal, G. and Werner, R. F.},
  journal = {Phys. Rev. A},
  volume = {65},
  issue = {3},
  pages = {032314},
  numpages = {11},
  year = {2002},
  month = {Feb},
  publisher = {American Physical Society},
  doi = {10.1103/PhysRevA.65.032314},
  url = {https://link.aps.org/doi/10.1103/PhysRevA.65.032314}
}

@article{PhysRevE.93.022128,
  title = {Nonzero-temperature entanglement negativity of quantum spin models: Area law, linked cluster expansions, and sudden death},
  author = {Sherman, Nicholas E. and Devakul, Trithep and Hastings, Matthew B. and Singh, Rajiv R. P.},
  journal = {Phys. Rev. E},
  volume = {93},
  issue = {2},
  pages = {022128},
  numpages = {10},
  year = {2016},
  month = {Feb},
  publisher = {American Physical Society},
  doi = {10.1103/PhysRevE.93.022128},
  url = {https://link.aps.org/doi/10.1103/PhysRevE.93.022128}
}

@article{PhysRevLett.96.110404,
  title = {Topological Entanglement Entropy},
  author = {Kitaev, Alexei and Preskill, John},
  journal = {Phys. Rev. Lett.},
  volume = {96},
  issue = {11},
  pages = {110404},
  numpages = {4},
  year = {2006},
  month = {Mar},
  publisher = {American Physical Society},
  doi = {10.1103/PhysRevLett.96.110404},
  url = {https://link.aps.org/doi/10.1103/PhysRevLett.96.110404}
}

@article{PhysRevA.81.032304,
  title = {Multipartite entanglement measures and quantum criticality from matrix and tensor product states},
  author = {Huang, Ching-Yu and Lin, Feng-Li},
  journal = {Phys. Rev. A},
  volume = {81},
  issue = {3},
  pages = {032304},
  numpages = {9},
  year = {2010},
  month = {Mar},
  publisher = {American Physical Society},
  doi = {10.1103/PhysRevA.81.032304},
  url = {https://link.aps.org/doi/10.1103/PhysRevA.81.032304}
}

@article{PhysRevA.62.062314,
  title = {Three qubits can be entangled in two inequivalent ways},
  author = {D\"ur, W. and Vidal, G. and Cirac, J. I.},
  journal = {Phys. Rev. A},
  volume = {62},
  issue = {6},
  pages = {062314},
  numpages = {12},
  year = {2000},
  month = {Nov},
  publisher = {American Physical Society},
  doi = {10.1103/PhysRevA.62.062314},
  url = {https://link.aps.org/doi/10.1103/PhysRevA.62.062314}
}

@article{PhysRevA.68.042307,
  title = {Geometric measure of entanglement and applications to bipartite and multipartite quantum states},
  author = {Wei, Tzu-Chieh and Goldbart, Paul M.},
  journal = {Phys. Rev. A},
  volume = {68},
  issue = {4},
  pages = {042307},
  numpages = {12},
  year = {2003},
  month = {Oct},
  publisher = {American Physical Society},
  doi = {10.1103/PhysRevA.68.042307},
  url = {https://link.aps.org/doi/10.1103/PhysRevA.68.042307}
}

@article{PhysRevB.82.155120,
  title = {Visualizing elusive phase transitions with geometric entanglement},
  author = {Or\'us, Rom\'an and Wei, Tzu-Chieh},
  journal = {Phys. Rev. B},
  volume = {82},
  issue = {15},
  pages = {155120},
  numpages = {6},
  year = {2010},
  month = {Oct},
  publisher = {American Physical Society},
  doi = {10.1103/PhysRevB.82.155120},
  url = {https://link.aps.org/doi/10.1103/PhysRevB.82.155120}
}

@article{PhysRevA.93.062341,
  title = {Geometric entanglement and quantum phase transitions in two-dimensional quantum lattice models},
  author = {Shi, Qian-Qian and Wang, Hong-Lei and Li, Sheng-Hao and Cho, Sam Young and Batchelor, Murray T. and Zhou, Huan-Qiang},
  journal = {Phys. Rev. A},
  volume = {93},
  issue = {6},
  pages = {062341},
  numpages = {10},
  year = {2016},
  month = {Jun},
  publisher = {American Physical Society},
  doi = {10.1103/PhysRevA.93.062341},
  url = {https://link.aps.org/doi/10.1103/PhysRevA.93.062341}
}

@article{Islam2015,
  author  = {Islam, Rajibul and Ma, Ruichao and Preiss, Philipp M. and Tai, M. Eric and Lukin, Alexander and Rispoli, Matthew and Greiner, Markus},
  title   = {Measuring entanglement entropy in a quantum many-body system},
  journal = {Nature},
  volume  = {528},
  number  = {7580},
  pages   = {77--83},
  year    = {2015},
  month   = dec,
  issn    = {1476-4687},
  doi     = {10.1038/nature15750}
}

@Article{Haffner2005,
author={H{\"a}ffner, H.
and H{\"a}nsel, W.
and Roos, C. F.
and Benhelm, J.
and Chek-al-kar, D.
and Chwalla, M.
and K{\"o}rber, T.
and Rapol, U. D.
and Riebe, M.
and Schmidt, P. O.
and Becher, C.
and G{\"u}hne, O.
and D{\"u}r, W.
and Blatt, R.},
title={Scalable multiparticle entanglement of trapped ions},
journal={Nature},
year={2005},
month={Dec},
day={01},
volume={438},
number={7068},
pages={643-646},
issn={1476-4687},
doi={10.1038/nature04279},
url={https://doi.org/10.1038/nature04279}
}

@Article{Osterloh2002,
author={Osterloh, A.
and Amico, Luigi
and Falci, G.
and Fazio, Rosario},
title={Scaling of entanglement close to a quantum phase transition},
journal={Nature},
year={2002},
month={Apr},
day={01},
volume={416},
number={6881},
pages={608-610},
issn={1476-4687},
doi={10.1038/416608a},
url={https://doi.org/10.1038/416608a}
}

@article{Li_2024,
doi = {10.1088/1367-2630/ad273a},
url = {https://doi.org/10.1088/1367-2630/ad273a},
year = {2024},
month = {feb},
publisher = {IOP Publishing},
volume = {26},
number = {2},
pages = {023031},
author = {Li, Yan-Chao and Zhou, Yuan-Hang and Zhang, Yuan and Bai, Yan-Kui and Lin, Hai-Qing},
title = {Multipartite entanglement serves as a faithful detector for quantum phase transitions},
journal = {New Journal of Physics}
}

@article{PhysRevA.71.042306,
  title = {Localizable entanglement},
  author = {Popp, M. and Verstraete, F. and Mart\'{\i}n-Delgado, M. A. and Cirac, J. I.},
  journal = {Phys. Rev. A},
  volume = {71},
  issue = {4},
  pages = {042306},
  numpages = {18},
  year = {2005},
  month = {Apr},
  publisher = {American Physical Society},
  doi = {10.1103/PhysRevA.71.042306},
  url = {https://link.aps.org/doi/10.1103/PhysRevA.71.042306}
}

@article{PhysRevA.66.032110,
  title = {Entanglement in a simple quantum phase transition},
  author = {Osborne, Tobias J. and Nielsen, Michael A.},
  journal = {Phys. Rev. A},
  volume = {66},
  issue = {3},
  pages = {032110},
  numpages = {14},
  year = {2002},
  month = {Sep},
  publisher = {American Physical Society},
  doi = {10.1103/PhysRevA.66.032110},
  url = {https://link.aps.org/doi/10.1103/PhysRevA.66.032110}
}

@article{PhysRevLett.125.200501,
  title = {Mixed-State Entanglement from Local Randomized Measurements},
  author = {Elben, Andreas and Kueng, Richard and Huang, Hsin-Yuan (Robert) and van Bijnen, Rick and Kokail, Christian and Dalmonte, Marcello and Calabrese, Pasquale and Kraus, Barbara and Preskill, John and Zoller, Peter and Vermersch, Beno{\^{\i}}t},
  journal = {Phys. Rev. Lett.},
  volume = {125},
  issue = {20},
  pages = {200501},
  numpages = {6},
  year = {2020},
  month = {Nov},
  publisher = {American Physical Society},
  doi = {10.1103/PhysRevLett.125.200501},
  url = {https://link.aps.org/doi/10.1103/PhysRevLett.125.200501}
}

@article{PhysRevX.14.031035,
  title = {Many-Body Entropies and Entanglement from Polynomially Many Local Measurements},
  author = {Vermersch, Beno\^{\i}t and Ljubotina, Marko and Cirac, J. Ignacio and Zoller, Peter and Serbyn, Maksym and Piroli, Lorenzo},
  journal = {Phys. Rev. X},
  volume = {14},
  issue = {3},
  pages = {031035},
  numpages = {30},
  year = {2024},
  month = {Aug},
  publisher = {American Physical Society},
  doi = {10.1103/PhysRevX.14.031035},
  url = {https://link.aps.org/doi/10.1103/PhysRevX.14.031035}
}

@article{MA20252489,
title = {Multipartite entanglement measures: A review},
journal = {Fundamental Research},
volume = {5},
number = {6},
pages = {2489-2499},
year = {2025},
issn = {2667-3258},
doi = {10.1016/j.fmre.2024.03.031},
url = {https://www.sciencedirect.com/science/article/pii/S2667325824002590},
author = {Mengru Ma and Yinfei Li and Jiangwei Shang}
}

@article{RevModPhys.81.865,
  title = {Quantum entanglement},
  author = {Horodecki, Ryszard and Horodecki, Pawe\l{} and Horodecki, Micha\l{} and Horodecki, Karol},
  journal = {Rev. Mod. Phys.},
  volume = {81},
  issue = {2},
  pages = {865--942},
  numpages = {0},
  year = {2009},
  month = {Jun},
  publisher = {American Physical Society},
  doi = {10.1103/RevModPhys.81.865},
  url = {https://link.aps.org/doi/10.1103/RevModPhys.81.865}
}

@article{Frérot_2023,
doi = {10.1088/1361-6633/acf8d7},
url = {https://doi.org/10.1088/1361-6633/acf8d7},
year = {2023},
month = {sep},
publisher = {IOP Publishing},
volume = {86},
number = {11},
pages = {114001},
author = {Frérot, Irénée and Fadel, Matteo and Lewenstein, Maciej},
title = {Probing quantum correlations in many-body systems: a review of scalable methods},
journal = {Reports on Progress in Physics}
}

@article{PhysRevLett.80.2245,
  title = {Entanglement of Formation of an Arbitrary State of Two Qubits},
  author = {Wootters, William K.},
  journal = {Phys. Rev. Lett.},
  volume = {80},
  issue = {10},
  pages = {2245--2248},
  numpages = {0},
  year = {1998},
  month = {Mar},
  publisher = {American Physical Society},
  doi = {10.1103/PhysRevLett.80.2245},
  url = {https://link.aps.org/doi/10.1103/PhysRevLett.80.2245}
}

@article{braiorr2015numerical,
title = {Numerical Studies of Entanglement Properties in One- and Two-Dimensional Quantum Ising and XXZ Models}, 
author= {Braiorr-Orrs, B. and Weyrauch, M. and Rakov, M. V.},
volume={61}, 
url={https://ujp.bitp.kiev.ua/index.php/ujp/article/view/2019064}, DOI={10.15407/ujpe61.07.0613}, 
abstractNote={
We investigate entanglement properties of infinite one- and two-dimensional spin-1/2 quantum Ising and XXZ models. Tensor network methods (TI MPS with single-site update and TEBD for MPS, TERG and CTMRG with “simple update” for PEPS) are used to model the ground states of the studied models. Different entanglement measures, such as the one-site entanglement entropy, one-tangle, concurrence of formation and assistance, negativity and entanglement per bond are compared with respect to their ability to exhibit “structures” in the phase diagram of the models (e.g., phase transitions). We study the connection between symmetries and the entanglement of ground states and analyze short- and long-range entanglement through the entanglement monogamy.
}, 
number={7}, 
journal={Ukrainian Journal of Physics}, 
year={2016}, 
month={Jan.},
pages={613}
}

@article{RevModPhys.80.517,
  title = {Entanglement in many-body systems},
  author = {Amico, Luigi and Fazio, Rosario and Osterloh, Andreas and Vedral, Vlatko},
  journal = {Rev. Mod. Phys.},
  volume = {80},
  issue = {2},
  pages = {517--576},
  numpages = {0},
  year = {2008},
  month = {May},
  publisher = {American Physical Society},
  doi = {10.1103/RevModPhys.80.517},
  url = {https://link.aps.org/doi/10.1103/RevModPhys.80.517}
}

@article{PhysRevB.90.075132,
  title = {Universal behavior of the {Shannon} and {R}\'enyi mutual information of quantum critical chains},
  author = {Alcaraz, F. C. and Rajabpour, M. A.},
  journal = {Phys. Rev. B},
  volume = {90},
  issue = {7},
  pages = {075132},
  numpages = {10},
  year = {2014},
  month = {Aug},
  publisher = {American Physical Society},
  doi = {10.1103/PhysRevB.90.075132},
  url = {https://link.aps.org/doi/10.1103/PhysRevB.90.075132}
}

@article{PhysRevLett.111.017201,
  title = {Universal Behavior of the {Shannon} Mutual Information of Critical Quantum Chains},
  author = {Alcaraz, F. C. and Rajabpour, M. A.},
  journal = {Phys. Rev. Lett.},
  volume = {111},
  issue = {1},
  pages = {017201},
  numpages = {5},
  year = {2013},
  month = {Jul},
  publisher = {American Physical Society},
  doi = {10.1103/PhysRevLett.111.017201},
  url = {https://link.aps.org/doi/10.1103/PhysRevLett.111.017201}
}

@article{PhysRevB.85.165146,
  title = {Perfect sampling with unitary tensor networks},
  author = {Ferris, Andrew J. and Vidal, Guifre},
  journal = {Phys. Rev. B},
  volume = {85},
  issue = {16},
  pages = {165146},
  numpages = {10},
  year = {2012},
  month = {Apr},
  publisher = {American Physical Society},
  doi = {10.1103/PhysRevB.85.165146},
  url = {https://link.aps.org/doi/10.1103/PhysRevB.85.165146}
}

@article{Stephan_2014,
doi = {10.1088/1742-5468/2014/05/P05010},
url = {https://doi.org/10.1088/1742-5468/2014/05/P05010},
year = {2014},
month = {may},
publisher = {IOP Publishing and SISSA},
volume = {2014},
number = {5},
pages = {P05010},
author = {Stéphan, Jean-Marie},
title = {Emptiness formation probability, Toeplitz determinants, and conformal field theory},
journal = {Journal of Statistical Mechanics: Theory and Experiment}
}

@Article{Kyllu2026,
author={K{\"o}yl{\"u}o{\u{g}}lu, Nazl{\i} U{\u{g}}ur
and Majumder, Swarnadeep
and Amico, Mirko
and Mostame, Sarah
and van den Berg, Ewout
and Rajabpour, M. A.
and Minev, Zlatko
and Najafi, Khadijeh},
title={Measuring central charge on a universal quantum processor},
journal={Nature Communications},
year={2026},
month={Jan},
day={08},
volume={17},
number={1},
pages={305},
issn={2041-1723},
doi={10.1038/s41467-025-66775-9},
url={https://doi.org/10.1038/s41467-025-66775-9}
}

@article{PhysRevResearch.4.043221,
  title = {Circuit connectivity boosts by quantum-classical-quantum interfaces},
  author = {Wiersema, Roeland and Guerini, Leonardo and Carrasquilla, Juan Felipe and Aolita, Leandro},
  journal = {Phys. Rev. Res.},
  volume = {4},
  issue = {4},
  pages = {043221},
  numpages = {14},
  year = {2022},
  month = {Dec},
  publisher = {American Physical Society},
  doi = {10.1103/PhysRevResearch.4.043221},
  url = {https://link.aps.org/doi/10.1103/PhysRevResearch.4.043221}
}

@misc{guerini2021quasiprobabilisticstateoverlapestimatornisq,
      title={Quasiprobabilistic state-overlap estimator for {NISQ} devices}, 
      author={Leonardo Guerini and Roeland Wiersema and Juan Felipe Carrasquilla and Leandro Aolita},
      year={2021},
      eprint={2112.11618},
      archivePrefix={arXiv},
      primaryClass={quant-ph},
      url={https://arxiv.org/abs/2112.11618}, 
}

@book{1146355,
author = {Cover, Thomas M. and Thomas, Joy A.},
title = {Elements of Information Theory (Wiley Series in Telecommunications and Signal Processing)},
year = {2006},
isbn = {0471241954},
publisher = {Wiley-Interscience},
address = {USA}
}

@inproceedings{NIPS2017_3f5ee243,
 author = {Vaswani, Ashish and Shazeer, Noam and Parmar, Niki and Uszkoreit, Jakob and Jones, Llion and Gomez, Aidan N and Kaiser, \L ukasz and Polosukhin, Illia},
 booktitle = {Advances in Neural Information Processing Systems},
 editor = {I. Guyon and U. Von Luxburg and S. Bengio and H. Wallach and R. Fergus and S. Vishwanathan and R. Garnett},
 publisher = {Curran Associates, Inc.},
 title = {Attention is All you Need},
 url = {https://proceedings.neurips.cc/paper_files/paper/2017/file/3f5ee243547dee91fbd053c1c4a845aa-Paper.pdf},
 volume = {30},
 year = {2017}
}

@Article{Jiang2012,
author={Jiang, Hong-Chen
and Wang, Zhenghan
and Balents, Leon},
title={Identifying topological order by entanglement entropy},
journal = {Nat. Phys.},
year={2012},
month={Dec},
day={01},
volume={8},
number={12},
pages={902-905},
issn={1745-2481},
doi={10.1038/nphys2465},
url={https://doi.org/10.1038/nphys2465}
}

@article{PhysRevE.66.066110,
  title = {Cluster Monte Carlo simulation of the transverse Ising model},
  author = {Bl\"ote, Henk W. J. and Deng, Youjin},
  journal = {Phys. Rev. E},
  volume = {66},
  issue = {6},
  pages = {066110},
  numpages = {8},
  year = {2002},
  month = {Dec},
  publisher = {American Physical Society},
  doi = {10.1103/PhysRevE.66.066110},
  url = {https://link.aps.org/doi/10.1103/PhysRevE.66.066110}
}

@misc{lu2026quantumfisherinformationmatrix,
      title={Quantum {Fisher} information matrix via its classical counterpart from random measurements}, 
      author={Jianfeng Lu and Kecen Sha},
      year={2026},
      eprint={2509.08196},
      archivePrefix={arXiv},
      primaryClass={quant-ph},
      url={https://arxiv.org/abs/2509.08196}, 
}

@article{10.1147/rd.282.0135,
author = {Langdon, Glen G.},
title = {An introduction to arithmetic coding},
year = {1984},
issue_date = {March 1984},
publisher = {IBM Corp.},
address = {USA},
volume = {28},
number = {2},
issn = {0018-8646},
url = {https://doi.org/10.1147/rd.282.0135},
doi = {10.1147/rd.282.0135},
journal = {IBM J. Res. Dev.},
month = mar,
pages = {135--149},
numpages = {15}
}

@article{PhysRevResearch.2.023358,
  title = {Recurrent neural network wave functions},
  author = {Hibat-Allah, Mohamed and Ganahl, Martin and Hayward, Lauren E. and Melko, Roger G. and Carrasquilla, Juan},
  journal = {Phys. Rev. Res.},
  volume = {2},
  issue = {2},
  pages = {023358},
  numpages = {17},
  year = {2020},
  month = {Jun},
  publisher = {American Physical Society},
  doi = {10.1103/PhysRevResearch.2.023358},
  url = {https://link.aps.org/doi/10.1103/PhysRevResearch.2.023358}
}

@article{6ccd-wzhz,
  title = {Leveraging recurrence in neural network wavefunctions for large-scale simulations of Heisenberg antiferromagnets on the square lattice},
  author = {Moss, M. Schuyler and Wiersema, Roeland and Hibat-Allah, Mohamed and Carrasquilla, Juan and Melko, Roger G.},
  journal = {Phys. Rev. B},
  volume = {112},
  issue = {13},
  pages = {134450},
  numpages = {19},
  year = {2025},
  month = {Oct},
  publisher = {American Physical Society},
  doi = {10.1103/6ccd-wzhz},
  url = {https://link.aps.org/doi/10.1103/6ccd-wzhz}
}

@inbook{CoverThomasDataCompression05,

publisher = {John Wiley \& Sons, Ltd},
author    = {Cover, Thomas M. and Thomas, Joy A.},
isbn = {9780471748823},
title = {Data Compression},
booktitle = {Elements of Information Theory},
chapter = {5},
pages = {103-158},
doi = {10.1002/047174882X.ch5},
url = {https://onlinelibrary.wiley.com/doi/abs/10.1002/047174882X.ch5},
year = {2005}
}

@inbook{CoverThomasDataCompression17,
publisher = {John Wiley \& Sons, Ltd},
author    = {Cover, Thomas M. and Thomas, Joy A.},
isbn = {9780471748823},
title = {Universal Source Coding},
booktitle = {Elements of Information Theory},
chapter = {13},
pages = {427-462},
doi = {10.1002/047174882X.ch13},
url = {https://onlinelibrary.wiley.com/doi/abs/10.1002/047174882X.ch13},
year = {2005}
}

@article{PhysRevA.110.012454,
  title = {Local measurement strategies for multipartite entanglement quantification},
  author = {Coffman, Luke and Seshadri, Akshay and Smith, Graeme and Beckey, Jacob L.},
  journal = {Phys. Rev. A},
  volume = {110},
  issue = {1},
  pages = {012454},
  numpages = {16},
  year = {2024},
  month = {Jul},
  publisher = {American Physical Society},
  doi = {10.1103/PhysRevA.110.012454},
  url = {https://link.aps.org/doi/10.1103/PhysRevA.110.012454}
}

@article{PhysRevA.107.042406,
  title = {Quantifying multiparticle entanglement with randomized measurements},
  author = {Ohnemus, Sophia and Breuer, Heinz-Peter and Ketterer, Andreas},
  journal = {Phys. Rev. A},
  volume = {107},
  issue = {4},
  pages = {042406},
  numpages = {15},
  year = {2023},
  month = {Apr},
  publisher = {American Physical Society},
  doi = {10.1103/PhysRevA.107.042406},
  url = {https://link.aps.org/doi/10.1103/PhysRevA.107.042406}
}

@article{PhysRevB.80.184421,
  title = {Shannon and entanglement entropies of one- and two-dimensional critical wave functions},
  author = {St\'ephan, Jean-Marie and Furukawa, Shunsuke and Misguich, Gr\'egoire and Pasquier, Vincent},
  journal = {Phys. Rev. B},
  volume = {80},
  issue = {18},
  pages = {184421},
  numpages = {24},
  year = {2009},
  month = {Nov},
  publisher = {American Physical Society},
  doi = {10.1103/PhysRevB.80.184421},
  url = {https://link.aps.org/doi/10.1103/PhysRevB.80.184421}
}

@ARTICLE{Pasco1976SourceCA,
  author={Pasco, R.},
  journal={IEEE Transactions on Information Theory}, 
  title={Source coding algorithms for fast data compression (Ph.D. Thesis abstr.)}, 
  year={1977},
  volume={23},
  number={4},
  pages={548-548},
  doi={10.1109/TIT.1977.1055739}}

@inproceedings{
deletang2024language,
title={Language Modeling Is Compression},
author={Gregoire Deletang and Anian Ruoss and Paul-Ambroise Duquenne and Elliot Catt and Tim Genewein and Christopher Mattern and Jordi Grau-Moya and Li Kevin Wenliang and Matthew Aitchison and Laurent Orseau and Marcus Hutter and Joel Veness},
booktitle={The Twelfth International Conference on Learning Representations},
year={2024},
url={https://openreview.net/forum?id=jznbgiynus}
}

@Article{Torlai2018,
author={Torlai, Giacomo
and Mazzola, Guglielmo
and Carrasquilla, Juan
and Troyer, Matthias
and Melko, Roger
and Carleo, Giuseppe},
title={Neural-network quantum state tomography},
journal={Nat. Phys.},
year={2018},
month={May},
day={01},
volume={14},
number={5},
pages={447-450},
issn={1745-2481},
doi={10.1038/s41567-018-0048-5},
url={https://doi.org/10.1038/s41567-018-0048-5}
}

@misc{LZMASDK,
  title = {{LZMA SDK (Software Development Kit)}},
  howpublished = {\url{https://7-zip.org/sdk.html}},
  note = {Accessed: 2026-04-07},
  author = {Igor Pavlov}
}

@misc{Seward2019Bzip2,
  author       = {Seward, Julian},
  title        = {{Bzip2}},
  year         = {2019},
  howpublished = {\url{https://sourceware.org/bzip2/}},
  note         = {Accessed: 2026-04-07}
}

@ARTICLE{1055934,
  author={Ziv, J. and Lempel, A.},
  journal={IEEE Transactions on Information Theory}, 
  title={Compression of individual sequences via variable-rate coding}, 
  year={1978},
  volume={24},
  number={5},
  pages={530-536},
  doi={10.1109/TIT.1978.1055934}}

@article{PhysRevE.103.062141,
  title = {Vicsek model by time-interlaced compression: A dynamical computable information density},
  author = {Cavagna, A. and Chaikin, P. M. and Levine, D. and Martiniani, S. and Puglisi, A. and Viale, M.},
  journal = {Phys. Rev. E},
  volume = {103},
  issue = {6},
  pages = {062141},
  numpages = {10},
  year = {2021},
  month = {Jun},
  publisher = {American Physical Society},
  doi = {10.1103/PhysRevE.103.062141},
  url = {https://link.aps.org/doi/10.1103/PhysRevE.103.062141}
}

@article{PhysRevLett.123.178102,
  title = {Universal and Accessible Entropy Estimation Using a Compression Algorithm},
  author = {Avinery, Ram and Kornreich, Micha and Beck, Roy},
  journal = {Phys. Rev. Lett.},
  volume = {123},
  issue = {17},
  pages = {178102},
  numpages = {5},
  year = {2019},
  month = {Oct},
  publisher = {American Physical Society},
  doi = {10.1103/PhysRevLett.123.178102},
  url = {https://link.aps.org/doi/10.1103/PhysRevLett.123.178102}
}

@article{PhysRevLett.125.170601,
  title = {Correlation Lengths in the Language of Computable Information},
  author = {Martiniani, Stefano and Lemberg, Yuval and Chaikin, Paul M. and Levine, Dov},
  journal = {Phys. Rev. Lett.},
  volume = {125},
  issue = {17},
  pages = {170601},
  numpages = {5},
  year = {2020},
  month = {Oct},
  publisher = {American Physical Society},
  doi = {10.1103/PhysRevLett.125.170601},
  url = {https://link.aps.org/doi/10.1103/PhysRevLett.125.170601}
}

@Article{Carrasquilla2019,
author={Carrasquilla, Juan
and Torlai, Giacomo
and Melko, Roger G.
and Aolita, Leandro},
title={Reconstructing quantum states with generative models},
journal={Nat. Mach. Intell.},
year={2019},
month={Mar},
day={01},
volume={1},
number={3},
pages={155-161},
issn={2522-5839},
doi={10.1038/s42256-019-0028-1},
url={https://doi.org/10.1038/s42256-019-0028-1}
}

@article{
doi:10.1126/science.aau4963,
author = {Tiff Brydges  and Andreas Elben  and Petar Jurcevic  and Benoît Vermersch  and Christine Maier  and Ben P. Lanyon  and Peter Zoller  and Rainer Blatt  and Christian F. Roos },
title = {Probing {R}ényi entanglement entropy via randomized measurements},
journal = {Science},
volume = {364},
number = {6437},
pages = {260-263},
year = {2019},
doi = {10.1126/science.aau4963},
URL = {https://www.science.org/doi/abs/10.1126/science.aau4963}}

@article{chen2025zippingmanybodyquantumstates,
  title = {Zipping many-body quantum states: A scalable approach to diagonal entropy},
  author = {Chen, Yu-Hsueh and Grover, Tarun},
  journal = {Phys. Rev. B},
  volume = {114},
  issue = {23},
  pages = {235134},
  numpages = {23},
  year = {2026},
  month = {Oct},
  publisher = {American Physical Society},
  doi = {10.1103/85vz-n116},
  url = {https://link.aps.org/doi/10.1103/85vz-n116}
}

@article{PhysRevX.9.011031,
  title = {Quantifying Hidden Order out of Equilibrium},
  author = {Martiniani, Stefano and Chaikin, Paul M. and Levine, Dov},
  journal = {Phys. Rev. X},
  volume = {9},
  issue = {1},
  pages = {011031},
  numpages = {13},
  year = {2019},
  month = {Feb},
  publisher = {American Physical Society},
  doi = {10.1103/PhysRevX.9.011031},
  url = {https://link.aps.org/doi/10.1103/PhysRevX.9.011031}
}

@article{PhysRevResearch.7.L022023,
  title = {Lower bounds on entanglement entropy without twin copy},
  author = {Meurice, Yannick},
  journal = {Phys. Rev. Res.},
  volume = {7},
  issue = {2},
  pages = {L022023},
  numpages = {6},
  year = {2025},
  month = {Apr},
  publisher = {American Physical Society},
  doi = {10.1103/PhysRevResearch.7.L022023},
  url = {https://link.aps.org/doi/10.1103/PhysRevResearch.7.L022023}
}

@techreport{Burrows1994,
  author      = {Burrows, Michael and Wheeler, David J.},
  title       = {A Block-sorting Lossless Data Compression Algorithm},
  type        = {SRC Research Report},
  number      = {124},
  institution = {Digital Equipment Corporation, Systems Research Center},
  address     = {Palo Alto, CA},
  year        = {1994}
}

@Article{Elben2023,
author={Elben, Andreas
and Flammia, Steven T.
and Huang, Hsin-Yuan
and Kueng, Richard
and Preskill, John
and Vermersch, Beno{\^i}t
and Zoller, Peter},
title={The randomized measurement toolbox},
journal={Nature Reviews Physics},
year={2023},
month={Jan},
day={01},
volume={5},
number={1},
pages={9-24},
issn={2522-5820},
doi={10.1038/s42254-022-00535-2},
url={https://doi.org/10.1038/s42254-022-00535-2}
}

@misc{fitzek2024rydberggpt,
      title={{RydbergGPT}}, 
      author={David Fitzek and Yi Hong Teoh and Hin Pok Fung and Gebremedhin A. Dagnew and Ejaaz Merali and M. Schuyler Moss and Benjamin MacLellan and Roger G. Melko},
      year={2024},
      eprint={2405.21052},
      archivePrefix={arXiv},
      primaryClass={quant-ph},
      url={https://arxiv.org/abs/2405.21052}, 
}

@article{PhysRevB.90.045424,
  title = {Shannon and {R}\'enyi mutual information in quantum critical spin chains},
  author = {St\'ephan, Jean-Marie},
  journal = {Phys. Rev. B},
  volume = {90},
  issue = {4},
  pages = {045424},
  numpages = {18},
  year = {2014},
  month = {Jul},
  publisher = {American Physical Society},
  doi = {10.1103/PhysRevB.90.045424},
  url = {https://link.aps.org/doi/10.1103/PhysRevB.90.045424}
}

@article{Shannon1948,
  author={Shannon, C. E.},
  journal={The Bell System Technical Journal}, 
  title={A mathematical theory of communication}, 
  year={1948},
  volume={27},
  number={3},
  pages={379-423},
  doi={10.1002/j.1538-7305.1948.tb01338.x}}

@article{CIESLINSKI20241,
title = {Analysing quantum systems with randomised measurements},
journal = {Phys. Rep.},
volume = {1095},
pages = {1-48},
year = {2024},
issn = {0370-1573},
doi = {10.1016/j.physrep.2024.09.009},
url = {https://www.sciencedirect.com/science/article/pii/S0370157324003326},
author = {Paweł Cieśliński and Satoya Imai and Jan Dziewior and Otfried Gühne and Lukas Knips and Wiesław Laskowski and Jasmin Meinecke and Tomasz Paterek and Tamás Vértesi}
}

@article{huang2020predicting,
  title={Predicting many properties of a quantum system from very few measurements},
  author={Huang, Hsin-Yuan and Kueng, Richard and Preskill, John},
  journal={Nat. Phys.},
  doi={10.1038/s41567-020-0932-7},
  volume={16},
  number={10},
  pages={1050--1057},
  year={2020},
  publisher={Nature Publishing Group UK London}
}

@misc{teoh_autoregressive_2024,
      title={Autoregressive model path dependence near {Ising} criticality}, 
      author={Yi Hong Teoh and Roger G. Melko},
      year={2024},
      eprint={2408.15715},
      archivePrefix={arXiv},
      primaryClass={cs.LG},
      url={https://arxiv.org/abs/2408.15715}, 
}

@article{carrasquilla_machine_2017,
  title = {Machine learning phases of matter},
  volume = {13},
  issn = {1745-2473},
  doi = {10.1038/nphys4035},
  number = {5},
  journal = {Nature Physics},
  author = {Carrasquilla, Juan and Melko, Roger G.},
  year = {2017},
  pages = {431--434},
}

@article{bohrdt_analyzing_2021,
  title = {Analyzing {Nonequilibrium} {Quantum} {States} through {Snapshots} with {Artificial} {Neural} {Networks}},
  volume = {127},
  url = {https://link.aps.org/doi/10.1103/PhysRevLett.127.150504},
  doi = {10.1103/PhysRevLett.127.150504},
  number = {15},
  urldate = {2026-11-26},
  journal = {Phys. Rev. Lett.},
  publisher = {American Physical Society},
  author = {Bohrdt, A. and Kim, S. and Lukin, A. and Rispoli, M. and Schittko, R. and Knap, M. and Greiner, M. and Léonard, J.},
  month = oct,
  year = {2021},
  pages = {150504},
}

@article{miles_machine_2023,
  title = {Machine learning discovery of new phases in programmable quantum simulator snapshots},
  volume = {5},
  url = {https://link.aps.org/doi/10.1103/PhysRevResearch.5.013026},
  doi = {10.1103/physrevresearch.5.013026},
  number = {1},
  journal = {Phys. Rev. Res.},
  author = {Miles, Cole and Samajdar, Rhine and Ebadi, Sepehr and Wang, Tout T. and Pichler, Hannes and Sachdev, Subir and Lukin, Mikhail D. and Greiner, Markus and Weinberger, Kilian Q. and Kim, Eun-Ah},
  year = {2023},
  pages = {013026},
}

@article{schoulepnikoff_discovering_2026,
  title = {Discovering quantum phenomena with {Interpretable} {Machine} {Learning}},
  doi = {10.48550/arxiv.2604.16015},
  journal = {arXiv},
  author = {Schoulepnikoff, Paulin de and Nautrup, Hendrik Poulsen and Briegel, Hans J and Muñoz-Gil, Gorka},
  year = {2026},
}

@misc{cybinski_tetriscnn_2026,
  title = {{TetrisCNN} for interpretable detection of phases of matter from experimental quantum simulator data},
  url = {http://arxiv.org/abs/2609.20693},
  doi = {10.48550/arXiv.2609.20693},
  urldate = {2026-11-26},
  publisher = {arXiv},
  author = {Cybiński, Kacper and Zwol, Björn van and Enouen, James and Bornet, Guillaume and Lahaye, Thierry and Browaeys, Antoine and Georges, Antoine and Dawid, Anna},
  month = sep,
  year = {2026},
  note = {arXiv:2609.20693 [quant-ph]},
}

@article{wehner_higher_2008,
  title = {Higher entropic uncertainty relations for anti-commuting observables},
  volume = {49},
  issn = {0022-2488},
  url = {https://doi.org/10.1063/1.2943685},
  doi = {10.1063/1.2943685},
  number = {6},
  urldate = {2026-12-02},
  journal = {Journal of Mathematical Physics},
  author = {Wehner, Stephanie and Winter, Andreas},
  month = jun,
  year = {2008},
  pages = {062105},
}


\widetext

\appendix

\section{Proof of the RME's first lower bound}
\label{App:1st-lb}
Here, we prove the first lower bound to RME, given by Eq.~\eqref{1st-lb:3} in Sec.~\ref{subsec:1st-lb}. 
The proof proceeds in three steps. First, using the chain rule for Shannon entropy, we decompose the RME of the entire system into a sum of averaged single-qubit RMEs conditioned on preceding measurement outcomes. Second, using the Bloch representation of an arbitrary single-qubit density matrix, we establish a lower bound on its RME in terms of its purity. Finally, exploiting the purity of the conditional states of the unmeasured subsystem, we relate the single-qubit mixedness to entanglement and obtain the desired many-body lower bound.

For simplicity, we denote the RME of an $N$-spin pure state $\ket{\psi}$ by $S_{\mathrm{RM}}(\ket{\psi}) := S_{\mathrm{RM}}(A_1,\dots,A_N)$, where $A_i$ is the random variable representing the POVM outcome on spin $i$. By the chain rule for Shannon entropy,
\begin{equation}
    \label{1st-lb:1}
    S_{\mathrm{RM}}(A_1,\dots,A_N)
    = \sum_{i=1}^{N} S_{\mathrm{RM}}(A_i\mid\bm{A}_{<i}),
\end{equation}
where $\bm{A}_{<i}=(A_1,\dots,A_{i-1})$, with no conditioning for $i=1$. The conditional RME, $S_{\mathrm{RM}}(A_i|\bm{A}_{<i})$, can be written as 
\begin{equation}
    \label{1st-lb:2}
    \begin{split}
        S_{\mathrm{RM}}(A_i\mid\bm{A}_{<i}) &= \sum_{\bm{a}_{<i}} p_{\mathrm{RM}}(\bm{a}_{<i}) \; S_{\mathrm{RM}}(A_i\mid\bm{A}_{<i}=\bm a_{<i}) \\
        &= \sum_{\bm{a}_{<i}} p_{\mathrm{RM}}(\bm{a}_{<i}) \; \Big[-\sum_{a_i} p_{\mathrm{RM}}(a_i\mid\bm{a}_{<i}) \log_2 p_{\mathrm{RM}} (a_i\mid\bm{a}_{<i}) \Big] = \mathbb{E}_{\bm{a}_{<i}}[S_{\mathrm{RM}}(\varrho_{\mid\bm{a}_{<i}}^{(i)})].
    \end{split} 
\end{equation}
The term in square brackets is the RME of the reduced density matrix of spin $i$ conditioned on the measurement outcomes $\bm{a}_{<i}$ of the preceding spins, i.e. $S_{\mathrm{RM}}(\varrho_{\mid\bm{a}_{<i}}^{(i)})$. In the following, we show that $S_{\mathrm{RM}}(\varrho_{\mid\bm{a}_{<i}}^{(i)})$ is bounded from below by $ \big(\log_2 3 + \frac{2}{3} \big) + \frac{1}{3}C^2(\varrho_{\mid\bm{a}_{<i}}^{(i)})$, where $C$ is the \textit{concurrence} (explained below). For this, we need to prove the proposition below. 

\begin{mainresult}
For an arbitrary single-qubit state $\rho$ we have 
\begin{equation}
    \label{app:1st-lb:3}
    S_{\mathrm{RM}}(\rho) \ge \big(\frac{2}{3} + \log_2 3\big) + \frac{1}{3}C^2(\rho).
\end{equation}
\end{mainresult}
\begin{proof}
    Start by an RME of a general single-qubit density matrix $\rho=\frac{1}{2}(\mathrm{I} + \bm{r}\cdot \bm\sigma)$, where $\bm r =( r_x, r_y, r_z)$ is the Bloch vector, and $\bm{\sigma} = (X, Y, Z)$. If $\rho $ is measured in the $X$-basis, the two possible outcomes occur with probabilities $(1\pm r_x)/2$, so
    \begin{equation}
    \label{1st-lb:4}
        S_X(\rho)=h\Big(\frac{1+r_x}{2}\Big)
    \end{equation}
    where
    $h(p)=-p\log_2 p-(1-p)\log_2(1-p)$, the binary entropy function. The same applies to Pauli-$Y$ and -$Z$ bases.
    Since the measurement basis is chosen uniformly
at random, the chain rule for Shannon entropy gives
\begin{equation}
    \label{1st-lb:single-qubit-rme}
    S_{\mathrm{RM}}(\rho) = \log_2 3 +
    \frac{1}{3}\big(S_X(\rho)+S_Y(\rho)+S_Z(\rho)\big),
\end{equation}
where $\log_2 3$ accounts for the entropy of the basis choice.
Using the binary entropy inequality 
\begin{equation}
    \label{1st-lb:5}
    h\Big(\frac{1+t}{2} \Big)\ge 1-t^2, \qquad -1\le t\le1,
\end{equation}
which follows by bounding the terms of the Taylor expansion of $h((1+t)/2)$ around $t=0$ using $t^{2n}\le t^2$ for all $n\ge 1$, we get
\begin{equation}
    \label{1st-lb:6}
    S_X(\rho) + S_Y(\rho) + S_Z(\rho) \ge 3 - (r_x^2 +r_y^2 +r_z^2)=2+2 \big(1-\mathrm{Tr(\rho^2)\big)}.
\end{equation}
Combining this inequality with Eq.~\eqref{1st-lb:single-qubit-rme},
we obtain the following lower bound on the single-qubit RME
in terms of its purity
\begin{equation}
    \label{1st-lb:7}
    S_{\mathrm{RM}}(\rho) \ge \big(\log_2 3 + \frac{2}{3}\big) + \frac{2}{3} \big(1-\mathrm{Tr}(\rho^2)\big)
\end{equation}
When the qubit is part of a larger system in a pure state, then the mixedness of this single qubit comes entirely from its entanglement with the rest of the system. In particular, for a pure bipartite state $\ket{\psi}_{AB}$, this entanglement can be quantified by the concurrence, an entanglement monotone defined as $C(\ket{\psi}_{AB}) = \sqrt{2\big(1- \mathrm{Tr}(\rho_A^2) \big)}$. Denoting the concurrence by $C(\rho)$ for brevity, we can express the lower bound in terms of entanglement
\begin{equation}
    \label{1st-lb:8}
    S_{\mathrm{RM}}(\rho) \ge \big(\frac{2}{3} + \log_2 3\big) + \frac{1}{3}C^2(\rho).
\end{equation}
    
\end{proof} 
Consider we perform randomized Pauli measurement on the first $i-1$ spins. Since the corresponding POVM elements are rank-one operators, the conditional state of the remaining unmeasured spins is necessarily pure. Thus, any mixedness of the reduced density matrix of the $i$-th spin, $1-\mathrm{Tr}[(\varrho^{(i)}_{|\bm a_{<i}})^2]>0$, implies its entanglement with the rest of the unmeasured spins. As Eq.~\eqref{1st-lb:8} holds for the reduced state of any qubit belonging to a pure bipartite system, substituting it into Eq.~\eqref{1st-lb:2} yields
\begin{equation}
    \label{1st-lb:9}
    S_{\mathrm{RM}}(A_i \mid \bm A_{<i}) \ge \big(\frac{2}{3} + \log_2 3\big) +  \frac{1}{3}\mathbb{E}_{\bm{a}_{<i}}[C^2(\varrho_{\mid\bm{a}_{<i}}^{(i)})] \Rightarrow S_{\mathrm{RM}}(\ket{\psi}) \ge N \big(\frac{2}{3} + \log_2 3\big) + \frac{1}{3} \sum_{i=1}^N \mathbb{E}_{\bm{a}_{<i}}[C^2(\varrho_{\mid\bm{a}_{<i}}^{(i)})], 
\end{equation}
where we used Eq.~\eqref{1st-lb:1} in the last step. 

\section{Proof of the RME's second lower bound}
\label{App:2nd-lb}

Here, we prove the second lower bound on RME. The proof proceeds in two steps. First, using an established connection between multipartite concurrence and local randomized measurements, we express the multipartite concurrence in terms of the second moment of the randomized Pauli POVM distribution. Second, using the inequality between Shannon and second Rényi entropies, we obtain the desired lower bound.

\begin{mainresult}
For an $N$-spin pure state $\ket{\psi}$ with multipartite
concurrence $C_N(\ket{\psi})$, we have
\begin{equation}
    S_{\mathrm{RM}}(\ket{\psi}) \geq
   N \log_2{\big(\frac{9}{2}\big)} - \log_2 \Big(1 - \frac{C_N^2(\ket{\psi})}{4} \Big).
\end{equation}
\end{mainresult}

\begin{proof}
Computing the multipartite concurrence via Eq.~\eqref{lb:7} requires the purities of $2^N-2$ nontrivial subsets (the empty set and the full system have unit purity), a number that grows exponentially with the number of spins $N$. In Ref.~\cite{PhysRevA.107.042406} it is shown that $C_N$ can be obtained using local randomized measurement, via 
\begin{equation}
    \label{lb:8}
    C_N(\ket{\psi}) = 2\sqrt{1 - 3^N \mathbb{E}_{U}[p^2_U(\bm{s})]},
\end{equation}
where $U=\bigotimes_{i=1}^N U_i$ with independent Haar-random $U_i \in U(2)$, and $p_U(\bm{s}) = \operatorname{Tr}[U \rho U^\dagger \ketbra{\bm{s}}{\bm{s}}]$ is the probability of observing a given computational-basis outcome string $\bm{s}\in\{0,1\}^N$. As an aside, this relation provides an interesting physical interpretation of multipartite concurrence. Note that the average probability $\mathbb{E}_U[p_U(\bm{s})]=2^{-N}$ is independent of the underlying quantum state. Consequently, the second moment $\mathbb{E}_U[p_U^2(\bm{s})]$ determines the variance of this probability across random local measurement bases. Equation~\eqref{lb:8} thus implies that larger multipartite concurrence corresponds to smaller fluctuations of the probability of a given outcome string across measurement bases.

Returning to the proof, by Haar invariance, $\mathbb{E}_U[p^2_U(\bm{s})]$ is independent of the outcome string $\bm{s}$, hence 
\begin{equation}
    \mathbb{E}_U[p^2_U(\bm{s})] = \frac{1}{2^N} \sum_{\bm{s}'} \mathbb{E}_U[p^2_U(\bm{s}')].
\end{equation}

Since $p_U^2(\bm{s})$ is of second order in both $U$ and
$U^\dagger$, the Haar ensemble can be replaced by a unitary
2-design without changing its expectation value. In particular,
we can sample each $U_i$ uniformly from the single-qubit Clifford
group, which forms an exact unitary 2-design. Applying a random
single-qubit Clifford unitary followed by a computational-basis
measurement is equivalent to choosing a Pauli basis uniformly
at random, up to a relabeling of the measurement outcomes.
Since we sum over all outcome strings, this relabeling does
not affect the result. We therefore obtain
\begin{equation}
    \mathbb{E}_U[p_U^2(\bm{s})]
    = \frac{1}{2^N}\sum_{\bm{s}'}
    \mathbb{E}_{\bm{b}}[p_{\bm{b}}^2(\bm{s}')]
    = \frac{1}{2^N 3^N}
    \sum_{\bm{b},\bm{s}'}p_{\bm{b}}^2(\bm{s}').
\end{equation}

Recall that the randomized Pauli POVM distribution includes
both the probability of choosing the basis configuration
$\bm{b}$ and the conditional probability of observing the
outcome string $\bm{s}'$. Since the bases are chosen uniformly,
we have $p_{\mathrm{RM}}(\bm{a})=3^{-N}p_{\bm{b}}(\bm{s}')$,
where $\bm{a}=(\bm{b},\bm{s}')$. Substituting this relation
into the above expression yields
\begin{equation}
    \mathbb{E}_U[p_U^2(\bm{s})]
    = \frac{3^{2N}}{2^N 3^N}
    \sum_{\bm{a}}p_{\mathrm{RM}}^2(\bm{a})
    = \left(\frac{3}{2}\right)^N
    \sum_{\bm{a}}p_{\mathrm{RM}}^2(\bm{a}).
\end{equation}
Substituting this expression into Eq.~\eqref{lb:8} gives
an exact relation between the multipartite concurrence and
the second moment of the randomized Pauli POVM distribution:
\begin{equation}
    \label{lb:9}
    C_N(\ket{\psi}) = 2\sqrt{1 - \big(\frac{9}{2}\big)^N \sum_{\bm a} p_{\rm{RM}}^2(\bm a)}.
\end{equation}
Finally, the Shannon entropy of any probability distribution is lower bounded by its second Rényi entropy. Using this fact together with Eq.~\eqref{lb:9}, we obtain a lower bound on the RME in terms of the multipartite concurrence
\begin{equation}
    \begin{split}
    \label{app:lb:10}
    & S_{\text{RM}}(\ket{\psi}) \ge -\log_2{\Big[\sum_{\bm a} p^2_{\rm{RM}}(\bm{a})}\Big]\\
    & = N \log_2{\big(\frac{9}{2}\big)} - \log_2 \Big(1 - \frac{C_N^2(\ket{\psi})}{4} \Big).
    \end{split}
\end{equation}
\end{proof}

This bound increases monotonically with the multipartite concurrence and attains its minimum, $N \log_2(\frac{9}{2})$, for product states. This behavior can be understood in terms of the collision probability, $\sum_{\bm{a}}p_{\mathrm{RM}}^2(\bm{a})$, i.e., the probability that two independently sampled randomized measurement records are identical. Multipartite entanglement reduces this probability relative to that of pure product states by a factor of $1-C_N^2(\ket{\psi})/4$. Taking the negative logarithm converts this multiplicative reduction in collision probability into an additive increase in the second R\'enyi entropy, thereby raising the lower bound on the RME.

\section{Upper bound on RME for pure product states}
\label{app:upper-bound}

Here, we derive a tight upper bound on the RME of pure product states, meaning that any pure state whose RME exceeds this bound is necessarily entangled. The proof proceeds in three steps. First, we exploit the additivity of RME for product states to reduce the problem to finding the maximum RME of a single-qubit pure state. Second, using the Bloch representation and Jensen's inequality, we establish this maximum and identify the states that attain it. Finally, we extend the single-qubit upper bound to arbitrary pure product states.

\begin{mainresult}
For any $N$-qubit pure product state $\ket{\psi}=\bigotimes_{i=1}^{N}\ket{\phi_i}$, the RME satisfies
\begin{equation}
    \label{appendix:upper-bound-final}
    S_{\mathrm{RM}}(\ket{\psi})
    \le N\left[
        \log_2 3 +
        h\Big(\frac{1+1/\sqrt{3}}{2}\Big)
    \right]
    \approx 2.33\,N.
\end{equation}
This bound is tight.
\end{mainresult}

\begin{proof}
For a pure product state $\ket{\psi} = \bigotimes_{i=1}^{N} \ket{\phi_i}$, the conditional reduced density matrix $\varrho_{\mid\bm{a}_{<i}}^{(i)}$ of each spin in Eq.~\eqref{1st-lb:2} is simply the pure state $\ketbra{\phi_i}{\phi_i}$, independent of the previous outcomes. Consequently, the RME is additive, $S_{\mathrm{RM}}(\ket{\psi}) = \sum_{i=1}^{N} S_{\mathrm{RM}}(\ket{\phi_i})$, and it suffices to bound the RME of a single-qubit pure state $\ket{\phi}$.

According to Eq.~\eqref{1st-lb:4}, the Shannon entropy of the measurement outcomes in the Pauli basis $b\in\{X,Y,Z\}$ is $S_{b}=h(\frac{1+r_{b}}{2})$, where $r_b$ is the corresponding component of the Bloch vector. Averaging over the three bases gives
\begin{equation}
    \label{appendix:upper-bound-1}
    \mathbb{E}_{b} [S_{b}(\ket{\phi})] = \frac{1}{3}\sum_{b=X,Y,Z} h\Big(\frac{1 + r_b}{2}\Big).
\end{equation}
Since the binary entropy satisfies $h(\frac{1+r_b}{2}) = h(\frac{1-r_b}{2})$ and each term depends only on $\abs{r_b}$, we write Eq.~\eqref{appendix:upper-bound-1} in terms of $t_b = r_b^2$ and $f(t) = h(\frac{1+\sqrt{t}}{2})$. As $f(t)$ is strictly concave on $[0,1]$ \cite{wehner_higher_2008}, Jensen's inequality yields
\begin{equation}
    \label{appendix:upper-bound-2}
    \mathbb{E}_{b} [S_{b}(\ket{\phi})] = \frac{1}{3}\big[ f(t_x) + f(t_y) + f(t_z) \big] \le f\Big(\frac{t_x + t_y + t_z}{3}\Big) = f\Big(\frac{1}{3}\Big),
\end{equation}
where in the last step we used the unit length of the Bloch vector for pure states, $\sum_{b} t_b=1$. Due to the strict concavity of $f(t)$, the equality occurs if and only if $t_x = t_y = t_z$, i.e.,
\begin{equation}
    \label{appendix:upper-bound-3}
    r_x^2 = r_y^2 = r_z^2 = \frac{1}{3},
\end{equation}
for which states the randomness of the measurement outcomes is equally distributed among the three Pauli bases. Thus, after including the entropy associated with the random choice of measurement basis, we obtain the single-qubit upper bound:
\begin{equation}
    S_{\mathrm{RM}}(\ket{\phi})
    \leq \log_2 3 +
    h\Big(\frac{1+1/\sqrt{3}}{2}\Big).
\end{equation}
By additivity, the RME of any $N$-qubit pure product state therefore satisfies Eq.~\eqref{appendix:upper-bound-final}. The bound is saturated whenever every constituent qubit satisfies Eq.~\eqref{appendix:upper-bound-3}, establishing its tightness.
\end{proof}

Consequently, any pure state with $S_{\text{RM}}$ above this bound cannot be fully separable and is therefore entangled.

\section{Brief introduction to general-purpose compression algorithms}
\label{Appendix:intro-compression}
As explained in Sec.~\ref{sec:RME-algorithmic-compression}, general-purpose compression algorithms represent data more compactly without prior knowledge of the symbol statistics. A well-known example of this kind was introduced by Abraham Lempel and Jacob Ziv in 1977, commonly known as LZ77~\cite{1055714}. Since then, several improved variants of this coding idea have been developed, including the Lempel--Ziv--Markov chain algorithm (LZMA), which we use in this work. Here, we explain the basic idea of LZ77 and then briefly discuss LZMA and bzip2, which is based on a different compression scheme.

In essence, LZ77 scans the string from left to right and maintains two buffers: a search buffer holding the already encoded part of the string, and a look-ahead buffer holding the symbols that still need to be encoded. A symbol with no match in the search buffer is stored explicitly as a literal, denoted here by $(s,0)$. Otherwise, the encoder finds the longest sequence of upcoming symbols that has already appeared, and encodes it as a pair $(d,\ell)$. Here, $d$ is the distance back to the earlier occurrence, and $\ell$ is the number of matching symbols. This is one of several conventions for LZ77.

As an example, consider the binary string
\begin{equation}
   \mathbf{x}=abbabbba, 
\end{equation}
which has length $L=8$. The search buffer is initially empty, so the first symbol, $a$, is stored as $(a,0)$.  The encoder then moves to the second character, $b$, which has not appeared before, so it is stored as $(b,0)$. At the third position, the character is again $b$. Since $b$ is in the search buffer, the encoder checks whether a longer match exists. The look-ahead buffer begins with $ba$, but $ba$ does not occur in the search buffer $ab$, corresponding to the compressed representation $[(a,0),(b,0)]$. Therefore, the longest match is the single symbol $b$, one position back, which is encoded as $(1,1)$.

After this step, the buffer is $[(a,0),(b,0),(1,1)]$, which represents $abb$. At position $4$, the remaining string is $abbba$. Its first three symbols, $abb$, already appear at the beginning of the string, three positions back, so the positions $4$--$6$ are encoded as $(3,3)$. Consequently, the compressed representation so far is $[(a,0),(b,0),(1,1),(3,3)]$, which encodes $\mathbf{x}$ up to position $6$. At position $7$, the remaining string $ba$ already appears starting four positions back in the search buffer, so the final two symbols are encoded as $(4,2)$. Therefore, the final compressed representation of $\mathbf{x}$ is
\begin{equation}
    \mathcal{C}(\mathbf{x})=[(a,0),(b,0),(1,1),(3,3),(4,2)].
\end{equation}
Thus, LZ77 replaces repeated substrings with pointers that tell the decoder how far back to look and how many symbols to copy. Accordingly, strings with many repeated patterns are encoded efficiently, whereas strings with few repetitions are much less compressible. It has been proved that LZ77 compression is asymptotically optimal~\cite{286191}, meaning that for a string of independent and identically distributed (i.i.d.) symbols, the number of bits per symbol converges to the Shannon entropy of their distribution as the string length tends to infinity.

LZMA builds on the LZ77 idea of replacing repeated substrings with pairs $(d,\ell)$. In addition, it encodes the literals, match lengths, and distances with adaptive range coding, a method closely related to arithmetic coding (see Appendix~\ref{appendix:AC}).

We also used bzip2, another general-purpose lossless compressor. Unlike LZ77 and LZMA, it does not replace repeated substrings with pointers to earlier occurrences. Its central step is the Burrows--Wheeler transform (BWT)~\cite{Burrows1994}, applied block by block to the input string. The BWT is reversible and does not by itself compress the data. Instead, it permutes the symbols in each block so that identical ones tend to end up next to each other. The transformed block therefore often contains runs of identical symbols, which the subsequent coding steps (move-to-front coding, run-length encoding, and Huffman coding) compress efficiently. Thus, while LZ77-type compressors point explicitly to earlier occurrences of repeated substrings, bzip2 first transforms the data so that its regularities become easier to encode.

\section{Arithmetic coding}
\label{appendix:AC}

\begin{figure}
    \centering
    \includegraphics[width=320pt]{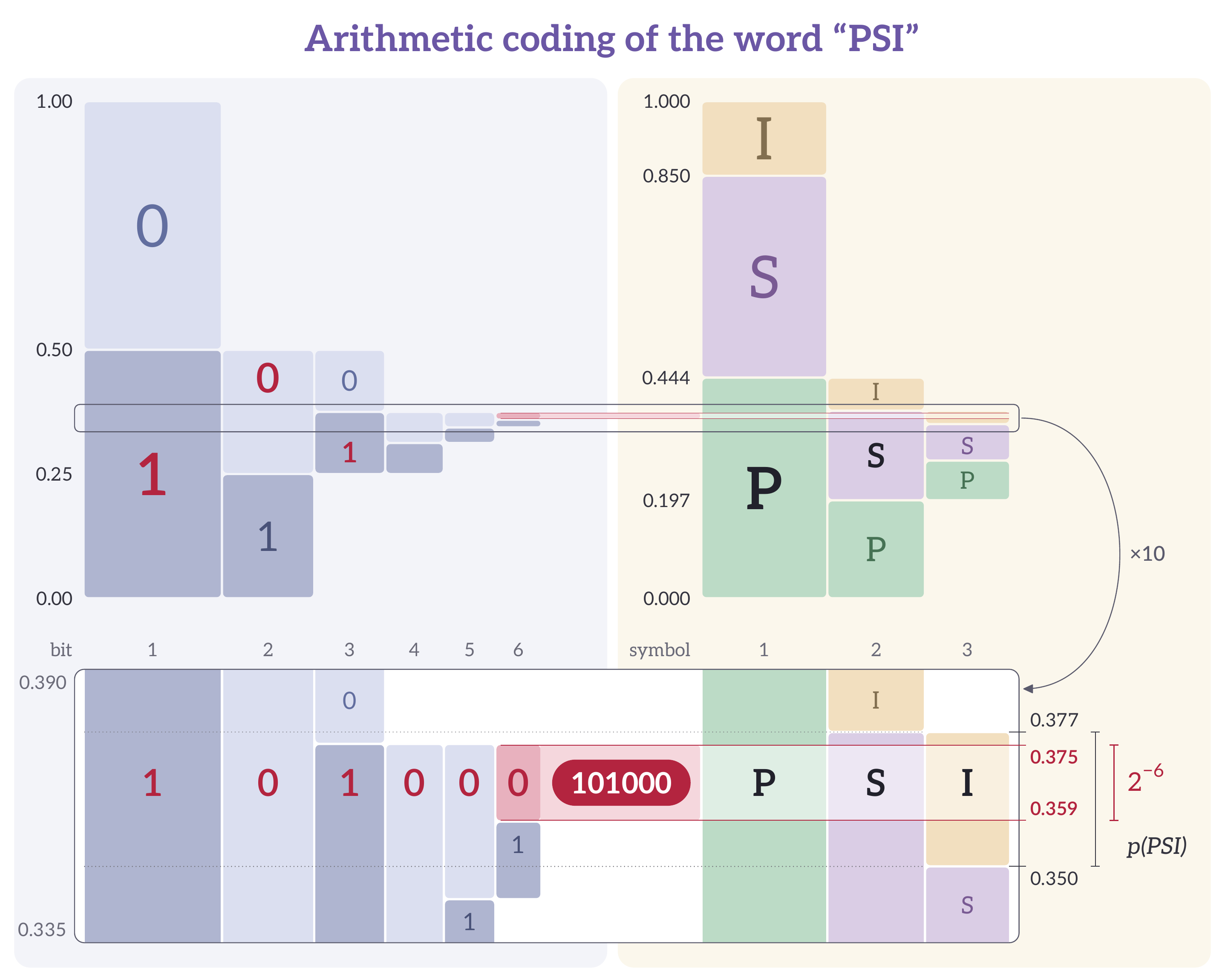}
    \caption{Arithmetic coding of the word “PSI”. Using the fixed probabilities $p(P)=0.444$, $p(S)=0.406$, and $p(I)=0.150$, the right panel recursively partitions $[0,1)$ and produces the interval associated with the sequence “PSI”. The left panel repeatedly divides $[0,1)$ into binary subintervals until one binary subinterval lies entirely within the interval for “PSI”. The label of this binary subinterval, $101000$, is the arithmetic code for “PSI”. }
    \label{fig:fig-7}
\end{figure}

The following explanation of arithmetic coding is inspired by Appendix A of Ref.~\cite{deletang2024language}. Unlike general-purpose compressors, arithmetic coding requires an estimate of the data statistics. Consider a sequence $X=(x_1,\ldots,x_N)$ of symbols from an alphabet $\mathcal{A}$. Arithmetic coding aims to represent $X$ by a number in $[0,1)$. Starting from $[0,1)$, each symbol $x_k$ shrinks the current interval by a factor equal to its conditional probability, $p(x_k \mid x_1,\ldots,x_{k-1})$. The final interval has length $p(X)$, so a number inside it can be specified with about $-\log_2 p(X)$ bits.

We illustrate the procedure with the word ``PSI'' in Fig.~\ref{fig:fig-7}. For simplicity, the probabilities in this example are the same at every step
\begin{equation}
    \label{appendix:ac_1}
    p(\mathrm{P})=0.444, \qquad p(\mathrm{S})=0.406, \qquad p(\mathrm{I})=0.150.
\end{equation}
Thus, the initial interval $[0,1)$ is divided into three subintervals,
\begin{equation}
    \label{appendix:ac_2}
    [0,1)=[0,0.444)_{P}\cup[0.444,0.850)_{S}\cup[0.850,1)_{I}.
\end{equation}
Since the first letter is $P$, we retain the interval $I_{\mathrm{P}}=[0,0.444)$.

Next, we divide $I_{\mathrm{P}}$ into three subintervals with the same relative lengths; the one corresponding to S is $I_{\mathrm{PS}} = [0.197136,0.377400)$. Finally, we divide $I_{\mathrm{PS}}$ in the same way and select the subinterval corresponding to I. This gives 
\begin{equation}
    \label{appendix:ac_3}
    I_{\mathrm{PSI}} = [0.3503604,0.377400).
\end{equation}
Therefore, any number inside $I_{\mathrm{PSI}}$ represents the word ``PSI''.

To store such a number as a finite binary string, we repeatedly halve $[0,1)$, labelling the lower half by $1$ and the upper half by $0$ at each step. We stop when one of the resulting binary intervals is fully contained in $I_{\mathrm{PSI}}$. As shown in the left panel of Fig.~\ref{fig:fig-7}, the binary interval labelled by $101000$ satisfies this condition
\begin{equation}
    \label{appendix:ac_4}
    [0.359375,0.375) \subset [0.3503604,0.377400).
\end{equation}
Hence, the six-bit string $101000$ can be used as the arithmetic code for ``PSI'', consistent with $-\log_2 p(\mathrm{PSI})\approx5.2$.

For decoding, the string $101000$ is first converted back to the binary interval $[0.359375,0.375)$. This interval lies inside the interval for P, then inside that for PS, and finally inside that for PSI, so the decoder, which knows the sequence length $N$, reconstructs ``PSI''.

In the example of Fig.~\ref{fig:fig-7}, the probability of the next symbol does not depend on the previous symbols,
\begin{equation}
    \label{appendix:ac_5}
    p(y \mid x_1,\ldots,x_{k-1})=p(y),
\end{equation}
for every symbol $y\in\mathcal{A}$ and every step $k$; for example, $p(\mathrm{S}\mid \mathrm{P})=p(\mathrm{S})$. The interval is therefore always divided in the same proportions.

In general, the distribution of the next symbol can depend on the previous ones. For a string of measurement outcomes, the interval at site $k$ is divided according to the conditional distribution $p(x_k\mid X_{<k})$, where $X_{<k}=(x_1,\ldots,x_{k-1})$ denotes the outcomes at the preceding sites.

Since $p(X)=\prod_{k=1}^{N}p(x_k\mid X_{<k})$, knowing these conditional distributions suffices to perform arithmetic coding on each shot, site by site. As stated above, the resulting code has approximately $-\log_2 p(X)$ bits, so more probable measurement shots receive shorter codes.

For the RNN--AC results, we apply the same procedure in base 6, using the arithmetic coder of Ref.~\cite{deletang2024language} with the conditional probabilities $p_{\bm\theta}(a_i \mid \bm a_{<i})$ of the trained RNN. For uniformly random sequences, the same coder with the uniform distribution gives $l(\bm a_{\mathrm{rnd}}) = N \log_2 6$, so that Eq.~\eqref{eq:13} reduces to the average compressed length per spin, $\mathbb{E}_{\bm a \sim p_{\mathrm{RM}}}[l(\bm a)]/N$.

\section{One- and two-dimensional RNN architecture}
\label{app:rnn_wvf}

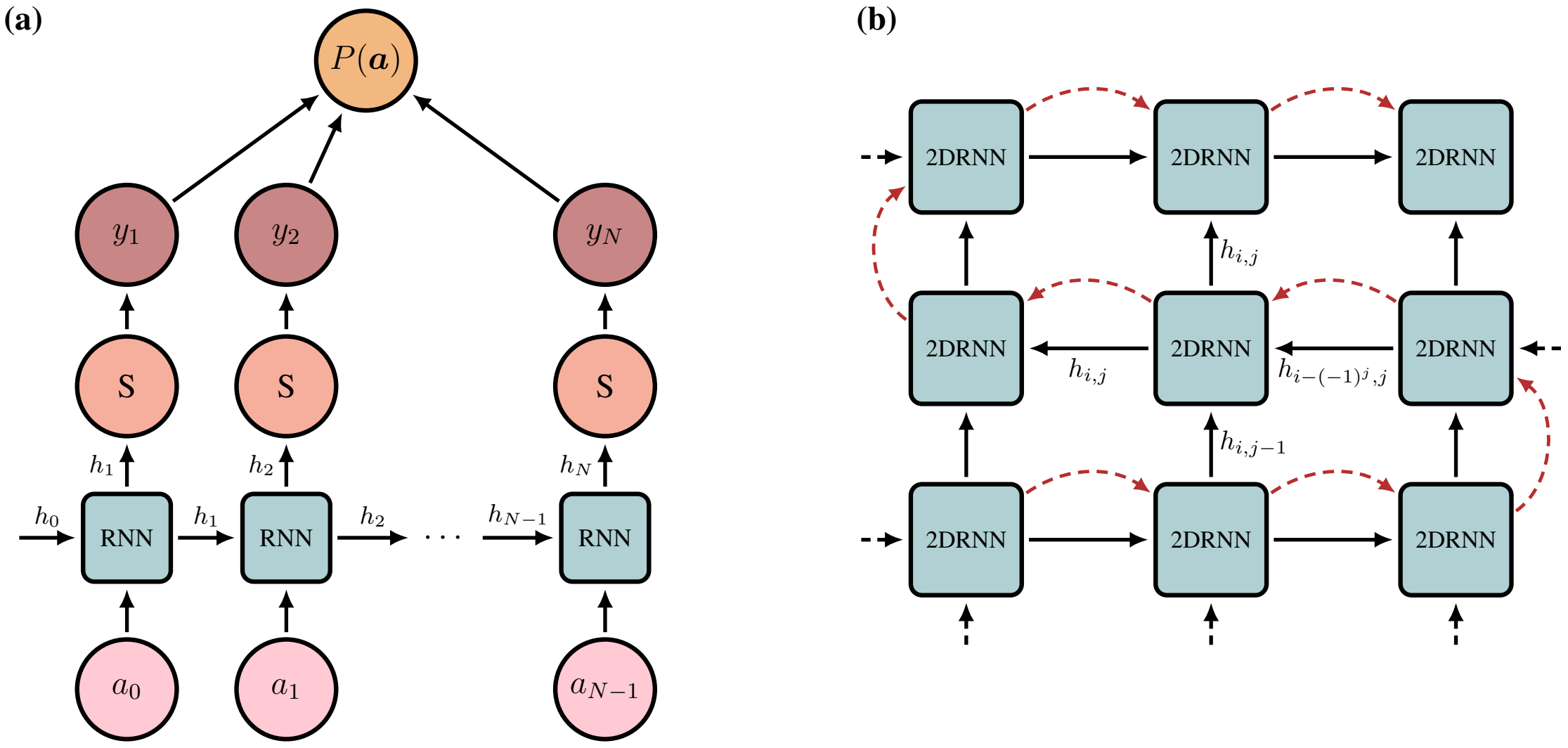
\begin{figure*}
    \centering
    \definecolor{rnnInput}{HTML}{FFCAD4}    
    \definecolor{rnnCell}{HTML}{B0D0D3}     
    \definecolor{rnnSoftmax}{HTML}{F7AF9D}  
    \definecolor{rnnOutput}{HTML}{C98686}   
    \definecolor{rnnProb}{HTML}{F2B880}     
    \definecolor{rnnPath}{HTML}{B62E2E}     

    \resizebox{\ifdim\width>\textwidth \textwidth\else\width\fi}{!}{%
    \begin{tikzpicture}[
        >={Latex[length=5pt,width=4.3pt]},
        every node/.style={align=center},
        outline/.style={draw=black, line width=1.2pt},
        RNN/.style={outline, fill=rnnCell, rectangle, rounded corners=3pt,
            minimum size=1.1cm, inner sep=2pt},
        RNN2D/.style={RNN, minimum size=1.45cm, inner sep=1pt},
        circ/.style={outline, fill=#1, circle, minimum size=1.25cm, inner sep=1pt,
            font=\large},
        data/.style={circ=rnnInput},
        softmax/.style={circ=rnnSoftmax},
        prob/.style={circ=rnnOutput},
        wave/.style={circ=rnnProb, inner sep=1.5pt},
        arrow/.style={->, line width=1pt, draw=black,
            shorten >=1.5pt, shorten <=1.5pt},
        hlabel/.style={inner sep=3.5pt},
        hlabel2D/.style={font=\normalsize, inner xsep=3pt, inner ysep=3.5pt},
        init/.style={arrow, dash pattern=on 2.5pt off 1.8pt},
        sampling/.style={overlay, ->, line width=0.9pt, draw=rnnPath, densely dashed,
            >={Latex[length=4.5pt,width=4pt]}, shorten >=1pt, shorten <=1pt},
        panel/.style={font=\bfseries, anchor=north west, inner sep=0pt},
        ]
        \def\gap{1.9cm}

        \begin{scope}[local bounding box=A, scale=0.75, transform shape]
            \def\dx{2.0}  
            \def\dy{1.9}  

            \foreach \name/\slot/\inp/\outp in {
                1/0/{a_0}/{y_1},
                2/1/{a_1}/{y_2},
                N/3/{a_{N-1}}/{y_N}}
            {
                \node[data]    (d\name) at (\slot*\dx, 0)     {$\inp$};
                \node[RNN]     (R\name) at (\slot*\dx, \dy)    {RNN};
                \node[softmax] (S\name) at (\slot*\dx, 2*\dy)  {S};
                \node[prob]    (P\name) at (\slot*\dx, 3*\dy)  {$\outp$};
                \draw[arrow] (d\name) -- (R\name);
                \draw[arrow] (R\name) -- node[hlabel, left]{$h_{\name}$} (S\name);
                \draw[arrow] (S\name) -- (P\name);
            }
            \node[font=\large] (dots) at (2*\dx, \dy) {$\cdots$};

            \draw[arrow] ([xshift=-0.85cm]R1.west) -- node[hlabel, above]{$h_0$} (R1);
            \draw[arrow] (R1)   -- node[hlabel, above]{$h_1$}     (R2);
            \draw[arrow] (R2)   -- node[hlabel, above]{$h_2$}     (dots);
            \draw[arrow] (dots) -- node[hlabel, above]{$h_{N-1}$} (RN);

            \node[wave] (P) at (1.5*\dx, 4.15*\dy) {$P(\bm{a})$};
            \draw[arrow] (P1) -- (P);
            \draw[arrow] (P2) -- (P);
            \draw[arrow] (PN) -- (P);
        \end{scope}

        \begin{scope}[shift={(A.east)}]
        \begin{scope}[xshift=\gap+1.03cm, yshift=-1.55cm,
                      local bounding box=B, scale=0.72, transform shape]
            \def\px{3.2}    
            \def\py{2.5}    
            \def\len{0.7}   

            \foreach \row in {0,1,2} {
                \foreach \col in {0,1,2} {
                    \node[RNN2D] (c-\row-\col) at (\col*\px, \row*\py) {2DRNN};
                }
            }

            \foreach \col [evaluate=\col as \nxt using int(\col+1)] in {0,1} {
                \foreach \row in {0,2} {
                    \draw[arrow]    (c-\row-\col) -- (c-\row-\nxt);
                    \draw[sampling] (c-\row-\col.38) to[bend left=35] (c-\row-\nxt.142);
                }
                \foreach \row in {1} {
                    \draw[arrow]    (c-\row-\nxt) -- (c-\row-\col);
                    \draw[sampling] (c-\row-\nxt.142) to[bend right=35] (c-\row-\col.38);
                }
            }

            \foreach \row [evaluate=\row as \nxt using int(\row+1)] in {0,1} {
                \foreach \col in {0,1,2} { \draw[arrow] (c-\row-\col) -- (c-\nxt-\col); }
            }

            \draw[sampling] (c-0-2.25)  to[bend right=55] (c-1-2.-25);
            \draw[sampling] (c-1-0.155) to[bend left=55]  (c-2-0.205);

            \foreach \col in {0,1,2} {
                \draw[init] ([yshift=-\len cm]c-0-\col.south) -- (c-0-\col);
            }
            \foreach \row in {0,2} { \draw[init] ([xshift=-\len cm]c-\row-0.west) -- (c-\row-0); }
            \foreach \row in {1}   { \draw[init] ([xshift=\len cm]c-\row-2.east)  -- (c-\row-2); }

            \path (c-0-1) -- node[hlabel2D, right]{$h_{i,j-1}$}         (c-1-1);
            \path (c-1-2) -- node[hlabel2D, below]{$h_{i-(-1)^j,j}$}    (c-1-1);
            \path (c-1-1) -- node[hlabel2D, below]{$h_{i,j}$}           (c-1-0);
            \path (c-1-1) -- node[hlabel2D, right]{$h_{i,j}$}           (c-2-1);
        \end{scope}
        \end{scope}

        \node[panel] at ([xshift=-0.1cm, yshift=0.05cm]A.north west) {(a)};
        \node[panel] at ([yshift=0.05cm]B.west |- A.north)            {(b)};
    \end{tikzpicture}%
    }

    \caption{
    Schematic representation of recurrent neural network probability models. (a) One-dimensional autoregressive RNN. The sequence is processed one spin outcome $a_n$ at a time; the hidden state $h_n$ is passed to the next recurrent cell and to a Softmax layer, producing the conditional probability weights $\bm{y}_n$. These conditional probabilities are multiplied to obtain $P(\bm{a})$. (b) Two-dimensional RNN on a $3\times3$ square lattice without periodic boundary conditions. A bulk cell at site $(i,j)$ receives the hidden states $h_{i,j-1}$ and $h_{i-(-1)^j,j}$ from its vertical and horizontal neighbours and passes on $h_{i,j}$ (solid black arrows). The curved dashed arrows show the sampling path in snake ordering, and the straight dashed black arrows indicate the initial hidden states, which are null vectors. Images are inspired by Refs.~\cite{PhysRevResearch.2.023358,6ccd-wzhz}.
    }
    \label{fig:RNN-combined-appendix}
\end{figure*}

To learn the distribution of the measurement outcomes we employed a Recurrent Neural Network (RNN) \cite{PhysRevResearch.2.023358, 6ccd-wzhz}, which is built on the product rule for probabilities

\begin{equation}
    \label{app:ato_reg}
    P(\bm{a}) = \prod^N_{n=1} P(a_n \mid a_{n-1}, \ldots, a_2, a_1),
\end{equation}
where $\bm{a} = (a_1, a_2, \dots, a_N)$ is a sequence of $N$ variables with $d_v$ possible values each. For our Pauli basis measurements $d_v=6$, and each $a_n$ is given to the network as a one-hot vector $\bm{a}_n$. The RNN applies the same recurrent cell to every element of the sequence: the cell receives the previous outcome $\bm{a}_{n-1}$ together with a hidden state $\bm{h}_{n-1}$ of dimension $d_h$, which carries the information on all the previous outcomes, and returns a new hidden state $\bm{h}_n$ [Fig.~\ref{fig:RNN-combined-appendix}(a)]. The parameters of the cell are the same for all sites, and $d_h$ controls the expressiveness of the RNN Ansatz. 

Each cell passes its hidden state to the next. This creates a causal relationship between individual spin outcomes in each measurement shot. A Softmax layer maps the hidden state to a normalized vector $\bm{y}_n$ of conditional probabilities. The product rule gives the probability of the full sequence as 
\begin{equation}
    p_{\bm{\theta}}(\bm{a}) = \prod^N_{n=1} \bm{y}_n \cdot \bm{a}_n, \qquad
    \bm{y}_n = \mathrm{Softmax}(U \bm{h}_n + \bm{c}).
\end{equation}
Here, $U$ is a $d_v \times d_h$ matrix,  $\bm{c} \in \mathbb{R}^{d_v}$ a bias vector, and $\bm{\theta}$ denotes all the trainable parameters of the network. Note that $p_{\bm \theta}$ is normalized to $1$, as $\bm{y}_n$ are normalized. 

In the context of neural quantum states, a standard choice for the recurrent cell \cite{PhysRevResearch.2.023358, 6ccd-wzhz, nh89-6jmf} is a Gated Recurrent Unit (GRU), given as
\begin{equation}
    \begin{split}
        \bm{r}_n &= \text{sig}\left(W_r  \left[\bm{h}_{n-1}; \bm{a}_{n-1} \right] + \bm{b}_r
        \right) \\
        \bm{u}_n &= \text{sig}\left(W_u  \left[\bm{h}_{n-1}; \bm{a}_{n-1} \right] + \bm{b}_u
        \right) \\
        \Tilde{\bm{h}}_n &=  \text{tanh} \left(W_c  \left[\bm{r}_n \odot \bm{h}_{n-1}; \bm{a}_{n-1} \right] + \bm{b}_c
        \right) \\
        \bm{h}_n &= (1 - \bm{u}_n) \odot \bm{h}_{n-1} + \bm{u}_n \odot \Tilde{\bm{h}}_n,
    \end{split}
\end{equation}
where $[\, ;]$ represents the concatenation of two vectors, $\odot$ the pointwise product and sig the sigmoid function. The gate $\bm{u}_n$ modulates the contributions of the previous hidden state $\bm{h}_{n-1}$ and of the current update $\Tilde{\bm{h}}_n$, while $\bm{r}_n$ chooses the components of $\bm{h}_{n-1}$ relevant for the current update. In practice we use the cuDNN-compatible variant of the GRU, which is the default implementation in TensorFlow and is presented in detail in Ref.~\cite{PhysRevResearch.2.023358}. It differs only in the third line, where $\bm{r}_n$ is applied after the weight matrix acts on $\bm{h}_{n-1}$. A hidden state dimension of $d_h=20$ gave sufficient accuracy for estimating RME of the 1D Hamiltonians, without an excessive training cost.

For the 2D systems we used a 2D RNN, which captures the correlations of the lattice better than a 1D chain of cells \cite{6ccd-wzhz}. 
Here, the cells form a two-dimensional grid, and each cell receives the hidden states and the outcomes of two neighboring cells, the previous one along its row and the one in the previous row (see Fig.~\ref{fig:RNN-combined-appendix}(b)). We used a network with open boundary conditions in both directions, where the missing neighboring cells at the edges of the grid are replaced by zero vectors, to train on data sets obtained with half-periodic boundary conditions. This is done without loss of generality, since the product rule holds for any probability distribution, irrespective of the boundary conditions of the underlying lattice. Following the ideas of previous works, the cell becomes a tensorized 2D Gated Recurrent Unit

\begin{equation}
\begin{split}
    \bm{u}_{i, j} &= \text{sig} \left( \left[\bm{a}_{i, j-1}; \bm{a}_{i-(-1)^j, j}  \right] \bm{T}_g \left[\bm{h}_{i, j-1}; \bm{h}_{i-(-1)^j, j}  \right] + \bm{b}_g \right) \\
    \Tilde{\bm{h}}_{i, j} &= \tanh\left( \left[\bm{a}_{i, j-1}; \bm{a}_{i-(-1)^j, j}  \right] \bm{T} \left[\bm{h}_{i, j-1}; \bm{h}_{i-(-1)^j, j}  \right] + \bm{b}\right) \\
    \bm{h}_{i, j} &= \bm{u}_{i, j} \odot \Tilde{\bm{h}}_{i, j} + (1 - \bm{u}_{i, j}) \odot \left( \left[ \bm{h}_{i, j-1}; \bm{h}_{i-(-1)^j, j}\right] \bm{W}_{\text{merge}} \right),
\end{split}
\end{equation}

where $i$ is the position of the cell along its row and $j = 0, 1, \ldots$ labels the rows. The sign $(-1)^j$ follows the snake-like autoregressive path, in which consecutive rows are visited in opposite directions; the choice of the path can significantly impact the ability of the RNN to learn the system \cite{teoh_autoregressive_2024}. A hidden state of dimension $d_h=64$ gave sufficient accuracy for the 2D TFIM studied in the paper. 

In contrast to the Variational Monte Carlo training protocol, we trained the model on the Pauli basis measurements of our system of choice. We trained the model on a set of $N_t$ shots, with the values of $N_t$ given in the main text, and then computed the cross-entropy with the learned distribution using a separate set of $5000$ shots. The training uses gradient descent on batches of shots, with an Adam optimizer, to minimize the cross-entropy $-\mathbb{E}_{\bm{a} \sim p_{\mathrm{RM}}}[\log p_{\bm{\theta}}(\bm{a})]$ between the outcome distribution $p_{\mathrm{RM}}$ and $p_{\bm{\theta}}$, which is bounded from below by the Shannon entropy of $p_{\mathrm{RM}}$ and reaches it only when $p_{\bm{\theta}} = p_{\mathrm{RM}}$.

\section{Transformer model, data, and training}
\label{app:transformer_estimator}

We model the randomized Pauli measurement distribution with a single conditional autoregressive transformer. For each transverse field $g$ and chain length $N$, the TFIM ground state is computed by exact diagonalization, and measurement strings $\bm a=(a_1,\ldots,a_N)$ are sampled from the exact randomized-measurement distribution $p_{\rm RM}(\bm a\mid g,N)$. Each local outcome $a_i\in\{0,\ldots,5\}$ is treated as a discrete token encoding both the Pauli basis and the corresponding measurement result.

The transformer is conditioned on both $g$ and $N$ and represents the joint probability by the causal factorization given in Eq.~\eqref{app:ato_reg}.

In the numerical experiments, we used one model to train on all system sizes
$N=4,6,8,10,12,14,16$. To batch different lengths together, all strings were represented with a fixed maximum length $N_{\max}=16$; shorter chains were padded, and padded positions were masked out of the loss and likelihood. Therefore only the physical sites $i\le N$ contribute to $\log p_{\bm \theta}(\bm a\mid g,N)$.

\begin{figure*}[t]
    \centering
    \definecolor{tfInput}{HTML}{FFCAD4}   
    \definecolor{tfCell}{HTML}{B0D0D3}     
    \definecolor{tfLinear}{HTML}{F7AF9D}   
    \definecolor{tfSoftmax}{HTML}{C98686} 
    \definecolor{tfProb}{HTML}{F2B880}    
    \definecolor{tfGrad}{HTML}{B62E2E}
    \resizebox{\ifdim\width>\textwidth \textwidth\else\width\fi}{!}{%
    \begin{tikzpicture}[
        font=\footnotesize,
        >={Latex[length=6.5pt,width=5.5pt]},
        node distance=0.5cm,
        every node/.style={align=center},
        outline/.style={draw=black, line width=1.2pt},
        block/.style={outline, fill=#1, rounded corners=3pt,
            minimum width=3.1cm, minimum height=0.66cm, inner xsep=2.5pt, inner ysep=3pt},
        smallblock/.style={outline, fill=#1, rounded corners=3pt,
            minimum height=0.55cm, inner xsep=5pt, inner ysep=2pt},
        stack/.style={draw=black, line width=1pt, dash pattern=on 4pt off 2.5pt,
            rounded corners=5pt, inner sep=6pt},
        arrow/.style={->, line width=1pt, draw=black,
            shorten >=1.5pt, shorten <=1.5pt},
        skip/.style={->, line width=1pt, draw=black!55, rounded corners=5pt,
            shorten >=1.5pt},
        branch/.style={circle, fill=black!55, inner sep=0pt, minimum size=4pt},
        grad/.style={->, line width=1pt, draw=tfGrad, densely dashed,
            shorten >=2pt, shorten <=2pt},
    ]

        \node[block=tfSoftmax] (softmax)
            {Softmax\\$p_{\bm\theta}(a_i\,|\,\bm{a}_{<i},g,N)$};
        \node[block=tfLinear, below=of softmax] (linear) {Linear};

        \node[block=tfCell!40, below=0.75cm of linear] (addnorm2) {Add \& Norm};
        \node[block=tfCell,    below=0.6cm of addnorm2] (ffn)      {Feed Forward};
        \node[block=tfCell!40, below=0.6cm of ffn]      (addnorm1) {Add \& Norm};
        \node[block=tfCell,    below=0.6cm of addnorm1] (attn)
            {Masked Multi-Head\\Self-Attention};

        \coordinate (b1) at ($(attn.south)+(0,-0.45)$);
        \coordinate (b2) at ($(addnorm1.north)!0.3!(ffn.south)$);
        \coordinate (rx) at ($(attn.east)+(0.5,0)$);

        \node[stack, fit=(attn)(addnorm1)(ffn)(addnorm2)(b1)(rx),
              label={[font=\small]left:$\times 6$}] (decoder) {};

        \node[block=tfInput, below=1.25cm of attn] (inputsum)
            {Input representation\\token + position + $e_g$ + $e_N$};
        \node[smallblock=tfInput!45, below=0.6cm of inputsum] (pos)    {positions};
        \node[smallblock=tfInput!45, left=0.3cm of pos]       (tokens) {shifted tokens};
        \node[smallblock=tfInput!45, right=0.3cm of pos, minimum width=1.2cm] (cond) {$g,N$};

        \node[block=tfProb, right=1.3cm of linear, minimum width=3.4cm] (logprob)
            {sequence log-likelihood\\$\log p_{\bm\theta}(\bm{a}\,|\,g,N)$};
        \node[block=tfGrad!30, above=0.55cm of logprob, minimum width=3.4cm] (score)
            {score\\$\partial_g\log p_{\bm\theta}(\bm{a}\,|\,g,N)$};

        \foreach \src in {tokens, pos, cond} { \draw[arrow] (\src) -- (inputsum); }
        \draw[arrow] (inputsum) -- (attn);
        \draw[arrow] (attn)     -- (addnorm1);
        \draw[arrow] (addnorm1) -- (ffn);
        \draw[arrow] (ffn)      -- (addnorm2);
        \draw[arrow] (addnorm2) -- (linear);
        \draw[arrow] (linear)   -- (softmax);
        \draw[arrow] (linear)   -- (logprob);
        \draw[arrow] (logprob)  -- (score);

        \draw[skip] (b1) -- (b1 -| rx) |- (addnorm1.east);
        \draw[skip] (b2) -- (b2 -| rx) |- (addnorm2.east);
        \node[branch] at (b1) {};
        \node[branch] at (b2) {};

        \draw[grad, rounded corners=6pt] (score.east) -- ++(0.7,0)
            |- node[pos=0.3, right, align=left, text=tfGrad]
                {differentiate\\with respect to $g$}
            (cond.east);
    \end{tikzpicture}%
    }
    \caption{
        Conditional autoregressive transformer used to model the randomized-measurement distribution. Shifted outcome tokens, lattice positions, and the conditioning variables $g,N$ are embedded and added before the stack of masked self-attention blocks. The entropy estimator uses the sequence log-likelihood, while the Fisher estimator differentiates the same scalar log-likelihood with respect to $g$.
    }
    \label{fig:transformer-architecture}
\end{figure*}
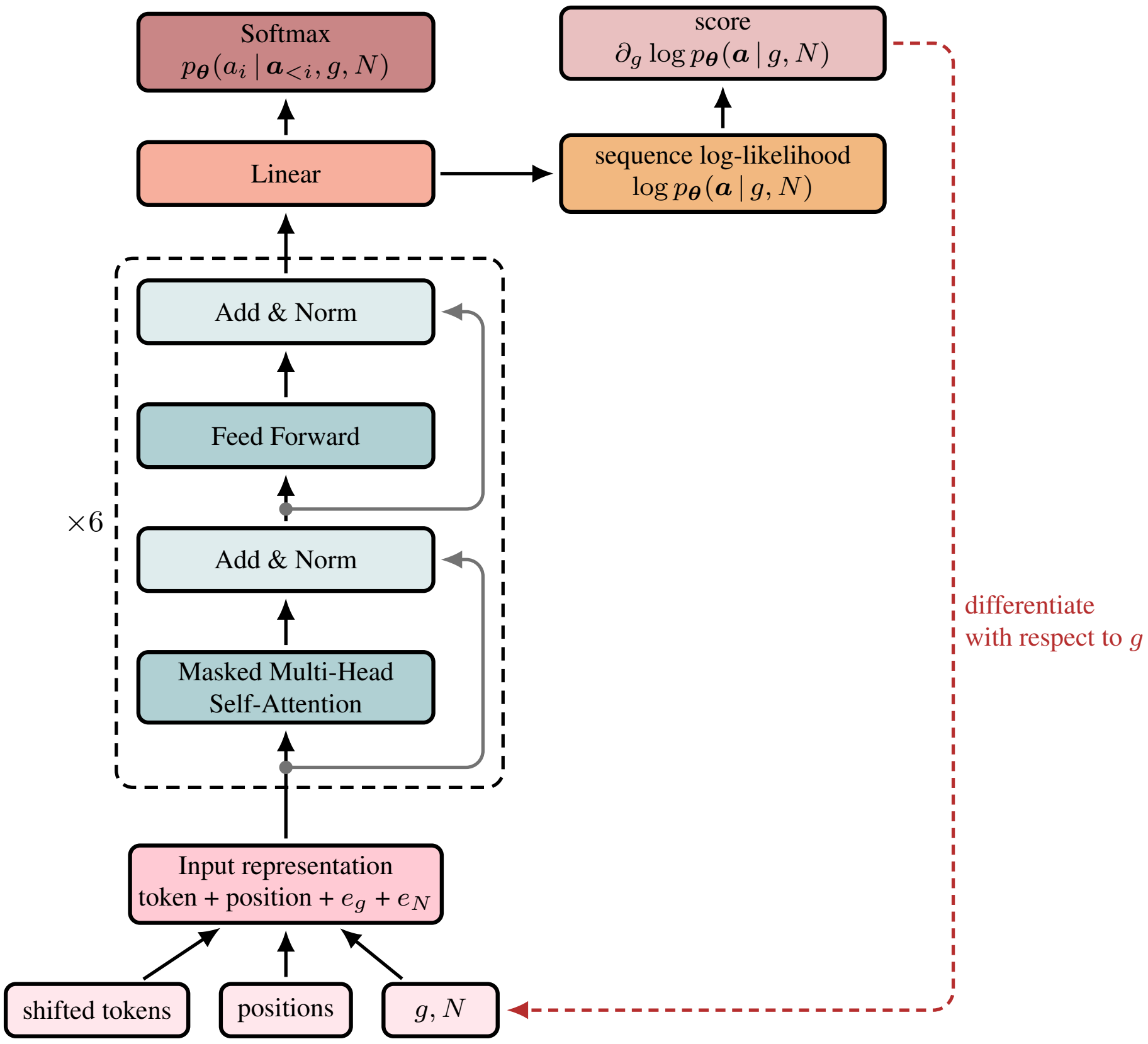

Before the causal transformer blocks, the initial representation at site $i$ is
\begin{equation}
    h_i^{(0)} = e_{\rm tok}(a_{i-1}) + e_{\rm pos}(i) + e_g(g) + e_N(N),
    \label{eq:transformer-input}
\end{equation}
where all terms are vectors of dimension $d_{\rm model}$. The token term $e_{\rm tok}(a_{i-1})$ embeds the shifted autoregressive input. At site $i$ the model receives the previous token $a_{i-1}$, with a beginning-of-sequence token at $i=1$. The position term $e_{\rm pos}(i)$ is a learned absolute embedding for each site $i=1,\ldots,N_{\max}$, following the positional-encoding idea of the Transformer architecture~\cite{NIPS2017_3f5ee243}. The conditioning terms $e_g(g)$ and $e_N(N)$ are obtained by separately normalizing $g$ and $N$, mapping each scalar to a vector with its own two-layer feed-forward network, and broadcasting the resulting vectors to all positions. The shared position table lets the model reuse spatial information across system sizes, while the explicit $N$-conditioning identifies the physical chain length. The complete conditional autoregressive architecture, including the evaluation of the sequence log-likelihood and the $g$-derivative used for the Fisher score, is shown schematically in Fig.~\ref{fig:transformer-architecture}.

The model used six causal transformer layers, eight attention heads, hidden dimension $256$, and feed-forward dimension $1024$. It was trained on the grid
\begin{equation}
    g\in\{0.50,0.55,\ldots,1.50\},
    \qquad
    N\in\{4,6,\ldots,16\},
\end{equation}
with $5\times10^5$ randomized-measurement shots per grid point. The field values
$g=0.75,0.85,0.95,1.05,1.15,1.25$ were held out to test interpolation in $g$. Training minimized the negative log-likelihood using AdamW with learning rate $3\times10^{-4}$, weight decay $10^{-2}$, and global batch size $12288$.

After training, the model provides both normalized likelihoods and ancestral samples. For each target $(g,N)$, we draw $M=10^5$ independent samples $\bm a^{(m)}\sim p_{\bm \theta}(\cdot|g,N)$ and estimate the randomized-measurement entropy as
\begin{equation}
    \widehat{S}_{{\rm RM},\bm \theta}(g,N) = \frac{1}{M} \sum_{m=1}^{M} \left[-\log_2 p_{\bm\theta}({\bm a}^{(m)} \mid g,N)\right].
\end{equation}
The classical Fisher information is estimated from the learned score,
\begin{equation}
    \widehat{F}_{c,N}^{\bm \theta}(g)
    =
    \frac{1}{M}
    \sum_{m=1}^{M}
    \left[
    \partial_g \log p_{\bm \theta}({\bm a}^{(m)}\mid g,N)
    \right]^2 .
\end{equation}
The score is evaluated by automatic differentiation,
\begin{equation}
    \partial_g \log p_{\bm \theta}(\bm a \mid g,N)
    =
    \partial_g
    \sum_{i=1}^{N}
    \log p_{\bm \theta}(a_i \mid a_{<i},g,N).
\end{equation}
The derivative is taken with respect to the scalar conditioning variable $g$, while the model parameters are fixed. Thus the derivative propagates through the learned $g$-embedding and all transformer layers, giving a differentiable estimate of the score without finite differences of neural-network outputs.

The exact-diagonalization reference is computed independently at each $(g,N)$. The ED entropy is estimated from exact probabilities of samples drawn from $p_{\rm RM}(\cdot \mid g,N)$. For the Fisher information, the score is approximated by a centered finite difference,
\begin{equation}
    \partial_g \log p_{\rm RM}(\bm a \mid g,N)
    \simeq
    \frac{
    \log p_{\rm RM}(\bm a \mid g+\epsilon,N)
    -
    \log p_{\rm RM}(\bm a \mid g-\epsilon,N)
    }{2\epsilon},
\end{equation}
and the squared score is averaged over samples drawn at the central field $g$. In the calculations shown, we used $M_{\rm ED}=10^5$ and $\epsilon=10^{-3}$.

The same likelihood has a compression interpretation. Since a normalized autoregressive model can be used for arithmetic coding, a string $\bm a$ has ideal code length
\begin{equation}
    \ell_{\bm \theta}(\bm a \mid g,N)
    =
    -\log_2 p_{\bm \theta}(\bm a \mid g,N)
\end{equation}
bits, up to coding overhead. The entropy estimate is therefore the average conditional code length, while the Fisher information measures how rapidly this learned compressed description changes with the Hamiltonian parameter $g$.

\section{Mutual information of measurement outcomes}
\label{appendix:mutual-information}
Let $\mathbf{M}^A=\{M_{\bm x}^A\}_{\bm x}$ and
$\mathbf{M}^B=\{M_{\bm y}^B\}_{\bm y}$ be POVMs on subsystems $A$ and
$B$, respectively. Measuring $\rho_{AB}$ with the product POVM
$\mathbf{M}^{AB}=\mathbf{M}^A\otimes\mathbf{M}^B$ yields the outcome $(\bm x,\bm y)$ with probability
\begin{equation}
    \label{appendix:MI-2}
    p_{\mathbf{M}^{AB}}(\bm x,\bm y)
    = \operatorname{Tr}\big[\rho_{AB}
      (M_{\bm x}^A\otimes M_{\bm y}^B)\big].
\end{equation}
The marginals are $p_{\mathbf{M}^A}(\bm x)
= \operatorname{Tr}[\rho_A M_{\bm x}^A]$ and
$p_{\mathbf{M}^B}(\bm y) = \operatorname{Tr}[\rho_B M_{\bm y}^B]$, where $\rho_A=\operatorname{Tr}_B\rho_{AB}$ and
$\rho_B=\operatorname{Tr}_A\rho_{AB}$. The Shannon mutual information between the measurement outcomes is
\begin{equation}
    \label{appendix:MI-3}
    I_{\mathbf{M}^{AB}}(A,B)
    = S_{\mathbf{M}^A}(A) + S_{\mathbf{M}^B}(B)
      - S_{\mathbf{M}^{AB}}(AB),
\end{equation}
where $S_{\mathbf M}$ denotes the Shannon entropy of the corresponding outcome distribution. In the following, we study this quantity for randomized Pauli measurements. In this appendix and in Fig.~\ref{fig:fig-8}, the system size is denoted by $L$ instead of $N$.
\subsection{Certifying product partitions using classical mutual information}
We now show that the classical mutual information of IC measurement outcomes (including randomized Pauli measurement) determines whether a state is a product state. For pure states, this is equivalent to detecting entanglement, since a pure state is separable if and only if it is a product state.
\begin{mainresult}
Let $\mathbf{M}^A$ and $\mathbf{M}^B$ be IC-POVMs on subsystems $A$ and $B$. For every bipartite state $\rho_{AB}$,
\begin{equation}
\label{appendix:MI-6}
I_{\mathbf{M}^{AB}}(A,B)=0 \quad \Longleftrightarrow \quad \rho_{AB}=\rho_A\otimes\rho_B.
\end{equation}
\end{mainresult}

\begin{figure}
    \centering
    \includegraphics[width=\textwidth]{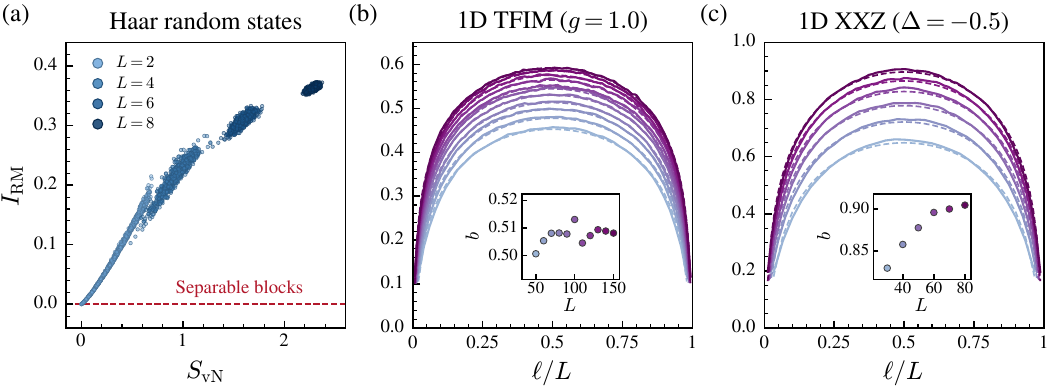}
    \caption{
    Shannon mutual information of randomized measurement outcomes, $I_{\mathrm{RM}}$. (a) $I_{\mathrm{RM}}$ as a function of the von Neumann entropy $S_{\mathrm{vN}}$ for the Haar-random states studied in Fig.~\ref{fig:fig-5}. For both quantities, the cut is fixed at $\ell=L/2$, and $1000$ pure states are plotted for each system size $L$. Here, $I_{\mathrm{RM}}$ is computed exactly, and the red dashed line indicates $I_{\mathrm{RM}}=0$, its value for two separable blocks. Panels (b) and (c) show the finite-size scaling of $I_{\mathrm{RM}}$ for the ground states of the 1D TFIM at $g=1$ and the 1D XXZ model at $\Delta=-0.5$ (the Luttinger-liquid phase), respectively. Both models have periodic boundary conditions. Here, $\ell$ is the number of sites in subsystem $A$ and $L$ is the system size. The solid lines show $I_{\mathrm{RM}}$ estimated from $10^5$ measurement shots, with the outcome probabilities computed exactly using the corresponding MPS. The dashed lines show fits to $I_{\mathrm{RM}} = \frac{b}{4} \ln\left[\frac{L}{\pi}\sin\left(\frac{\pi\ell}{L}\right)\right] + \gamma$. The insets show the fitted $b$ for each $L$, with markers colored to match the corresponding curves. In this figure, all entropies are computed with the natural logarithm.
    }
    \label{fig:fig-8}
\end{figure}

\begin{proof}
For two \emph{classical} random variables, the mutual information vanishes if and only if they are independent~\cite{1146355}. Therefore,
\begin{equation}
\label{appendix:MI-7}
I_{\mathbf{M}^{AB}}(A,B)=0 \quad \Longleftrightarrow \quad p_{\mathbf{M}^{AB}}(\bm x,\bm y)= p_{\mathbf{M}^{A}}(\bm x) \, p_{\mathbf{M}^{B}}(\bm y) \qquad
\text{for all }\bm x,\bm y.
\end{equation}
Since $\mathbf{M}^{AB}$ is also an IC-POVM, any state $\rho_{AB}$ can be written as~\cite{Carrasquilla2019}
\begin{equation}
    \label{appendix:MI-8}
    \rho_{AB} = \sum_{\bm x, \bm y, \bm x', \bm y'} p_{\mathbf{M}^{AB}}(\bm x, \bm y) \, T^{-1}_{\bm x \bm y, \bm x' \bm y'} \, M^{A}_{\bm x'} \otimes M^B_{\bm y'} ,
\end{equation}
where $T_{\bm x \bm y, \bm x' \bm y'} = \operatorname{Tr}\big[ M^{A}_{\bm x } M^{A}_{\bm x'}\big] \, \operatorname{Tr}\big[M^{B}_{\bm y} M^{B}_{\bm y'}\big]$ is the overlap matrix of the POVM elements. If $T$ is not invertible, a pseudoinverse $\tau$ satisfying $T \tau T = T$ can be used instead~\cite{guerini2021quasiprobabilisticstateoverlapestimatornisq, PhysRevResearch.4.043221}. Because $T = T^A \otimes T^B$, with $T^A_{\bm x \bm x'} = \operatorname{Tr}\big[M^A_{\bm x} M^A_{\bm x'}\big]$ and $T^B_{\bm y \bm y'} = \operatorname{Tr}\big[M^B_{\bm y} M^B_{\bm y'}\big]$, its inverse (or pseudoinverse) factorizes as $T^{-1} = (T^A)^{-1} \otimes (T^B)^{-1}$. For the forward implication of Eq.~\eqref{appendix:MI-6}, assume $I_{\mathbf{M}^{AB}}(A,B) = 0$. Inserting Eq.~\eqref{appendix:MI-7} into Eq.~\eqref{appendix:MI-8} then gives
\begin{equation}
    \label{appendix:MI-9}
    \rho_{AB} = \Big(\sum_{\bm x, \bm x'} p_{\mathbf{M}^A}(\bm x) \, (T^A)^{-1}_{\bm x \bm x'} \, M^{A}_{\bm x'} \Big) \otimes \Big(\sum_{\bm y, \bm y'} p_{\mathbf{M}^B}(\bm y) \, (T^B)^{-1}_{\bm y \bm y'} \, M^{B}_{\bm y'} \Big) = \rho_A \otimes \rho_{B}.
\end{equation}
For the converse, $\rho_{AB} = \rho_A \otimes \rho_B$ gives $p_{\mathbf{M}^{AB}}(\bm x,\bm y)= p_{\mathbf{M}^{A}}(\bm x) \, p_{\mathbf{M}^{B}}(\bm y)$ directly from Eq.~\eqref{appendix:MI-2}, and therefore $I_{\mathbf{M}^{AB}}(A,B) = 0$.
\end{proof}

Note that informational completeness is essential for the forward implication. If the POVM is not IC, an arbitrary $\rho_{AB}$ cannot be expressed in terms of the outcome probabilities, and Eq.~\eqref{appendix:MI-8} no longer holds.
Consequently, all correlations between $A$ and $B$ are witnessed by the classical mutual information of IC-POVM outcomes. For pure states, where all correlations are entanglement, $I_{\mathbf{M}^{AB}}(A,B)>0$ if and only if the state is entangled. For randomized Pauli measurements, note that the POVM is overcomplete, so its overlap matrix is not invertible and state reconstruction requires the pseudoinverse.

Fig.~\ref{fig:fig-8}(a) shows the mutual information $I_{\mathrm{RM}}$ of randomized Pauli measurement outcomes between the two halves of the system, for the pure Haar-random states considered in Fig.~\ref{fig:fig-5}. Here, $I_{\mathrm{RM}}$ is computed exactly and plotted versus the von Neumann entropy $S_{\mathrm{vN}}$ of one half. For the system sizes studied, $I_{\mathrm{RM}}$ tends to increase with the entanglement entropy between the two halves. As proved above, $I_{\mathrm{RM}}$ between the two halves is zero (red dashed line) if and only if the entanglement entropy is zero, i.e., the two halves form a product state.

\subsection{Finite-size scaling of the mutual information}
For a periodic critical chain of length $L$ in its ground state, let $A$ be a contiguous block of $\ell$ sites and $B$ its complement. The Rényi mutual information $I_n(\ell,L)$ is obtained by replacing the Shannon entropies in Eq.~\eqref{appendix:MI-3} with order-$n$ R\'enyi entropies. For local POVMs given by \emph{conformal bases}, the leading finite-size scaling is~\cite{Kyllu2026,PhysRevLett.111.017201,Stephan_2014,PhysRevB.90.045424,PhysRevB.90.075132}
\begin{equation}
    \label{appendix:MI-5}
    I_n(\ell,L) \simeq \frac{b_n}{4}
    \ln\left[\frac{L}{\pi}\sin\left(\frac{\pi\ell}{L}\right)\right]
    + \gamma_n ,
\end{equation}
where $\gamma_n$ is a non-universal constant and the coefficient $b_n$ is found to be universal in these bases~\cite{PhysRevB.90.045424}, although it is basis dependent in general~\cite{PhysRevB.90.075132}. For instance, for the ground state of the critical TFIM measured in the computational or Pauli-$X$ basis, $b_n = c\,n/(n-1)$ is predicted for $n>1$, where $c=1/2$ is the central charge of the conformal field theory (CFT) describing the model at its critical point. For critical Luttinger liquids ($c=1$), such as the XXZ chain with anisotropy $\Delta$, $b_n=c$ is expected in suitable conformal bases for $n<n_c$, with $b_n=c\,n/(n-1)$ for $n>n_c$, where the threshold $n_c$ depends on $\Delta$ and on the measurement basis~\cite{PhysRevB.90.045424,PhysRevB.90.075132,Kyllu2026}.

Our numerical results show that the Shannon mutual information $I_{\mathrm{RM}}$ associated with randomized Pauli measurements follows the finite-size scaling of Eq.~\eqref{appendix:MI-5}, as shown in Fig.~\ref{fig:fig-8}(b,c) for the ground states of the 1D TFIM at $g=1$ and the XXZ Heisenberg chain at $\Delta=-0.5$, respectively. The dashed lines are fits to Eq.~\eqref{appendix:MI-5} at $n=1$, and the insets show the fitted coefficient $b \equiv b_1$ for each system size.

For the TFIM, the fitted values of $b_1$ are close to the central charge $c=1/2$. However, even in the bases mentioned above for the TFIM, the coefficient of the Shannon mutual information is not expected to coincide exactly with $c$, so R\'enyi indices $n>1$ are needed to extract it. Similarly, for the XXZ chain, the fitted coefficients are close to, but do not exactly reproduce, the central charge $c=1$.

\end{document}